\documentclass{aa}
\usepackage[hidelinks]{hyperref}
\usepackage{txfonts}
\usepackage{graphicx}
\usepackage{natbib}
\usepackage{orcidlink}
\usepackage{placeins}
\bibpunct{(}{)}{;}{a}{}{,}

\begin{document}

   \title{Chromatic Doppler tomography: Exploring HD\,209458\,b and HD~189733\,b}

\author{Mariana A. F. de Melo e Sousa\inst{1,2,\dag} \and
        E. Cristo\inst{2}\orcidlink{0000-0001-5992-7589} \and
        H. M. Cegla\inst{3,4,}\thanks{UKRI Future Leaders Fellow} \and
        O. Demangeon\inst{2}\orcidlink{0000-0001-7918-0355}
}

\institute{
    \inst{1} Departamento de Física e Astronomia, Faculdade de Ciências, Universidade do Porto, Rua do Campo Alegre, 4169-007 Porto, Portugal\\
    \inst{2} Instituto de Astrofísica e Ciências do Espaço, Universidade do Porto, CAUP, Rua das Estrelas, 4150-762 Porto, Portugal\\
    \inst{3} Centre for Exoplanets and Habitability, University of Warwick, Coventry, CV4 7AL, UK\\
    \inst{4} Department of Physics, University of Warwick, Coventry, CV4 7AL, UK\\
    \inst{\dag} \email{marianademeloesousa@gmail.com}}
    \date{Received 19 May 2026 / Accepted 23 October 2026}

\abstract{High-resolution transmission spectroscopy is a powerful tool for characterising exoplanet atmospheres, but extracting broadband spectral information from ground-based observations remains challenging. Techniques such as the chromatic Rossiter--McLaughlin (CRM) method have enabled such characterisation, yet they exploit only a fraction of the information encoded in cross-correlation function (CCF) matrices.}
{We present a novel implementation of chromatic Doppler tomography (CDT) that retrieves broadband transmission spectra using the full information content of residual CCF matrices. This offers enhanced sensitivity to atmospheric features and transit geometry compared to CRM. Chromatic Doppler tomography was introduced in earlier work and subsequently developed into a SOAP-based forward-modelling approach. Building on the latter, our implementation performs a simultaneous fit of the master-out CCF and the residual CCF matrix. We applied it to HD\,189733\,b for the first time.}
{Chromatic Doppler tomography was applied to ESPRESSO observations of two hot Jupiters: HD\,209458\,b as a benchmark and HD\,189733\,b for the first time with this technique. We validated the implementation through injection-recovery tests and assessed the sensitivity of our results to noise levels and data reduction pipeline versions (DRS v2.3.1 vs\ v3.3.0).}
{For HD\,209458\,b, we retrieve a transmission spectrum spanning 380--790\,nm in good agreement with prior CRM and CDT studies. A distinct absorption feature near $\sim$480\,nm is consistent with TiO opacity, and an increasing planetary radius towards bluer wavelengths is consistent with models including Na absorption. Atmospheric retrieval using PLATON favours TiO-containing models, with the combined Na and TiO model achieving the lowest Bayesian information criterion and the TiO-only model following closely. For HD\,189733\,b, systematic differences between CDT and CRM results appear particularly in blue wavelength bins, likely driven by stellar activity. The near-coincidence of the barycentric Earth radial velocity with the systemic velocity on two nights further compounds telluric contamination for this target. The retrieved Rayleigh scattering slope is highly sensitive to pipeline choice, ranging from $\alpha \approx +3$ with telluric correction to $\alpha \approx -11$ without it.}
{This work further establishes CDT as a robust and complementary technique for atmospheric characterisation from ground-based high-resolution spectroscopy. For quiet stars, its enhanced sensitivity to line profile distortions improves atmospheric retrievals. For active stars, careful treatment of stellar contamination is required. A validated CDT implementation is available within the CaRM framework for systematic application to ESPRESSO and similar datasets.
}

\maketitle

\section{Introduction}

\par The development of high-resolution spectrographs, such as ESPRESSO
\citep{Pepe2021ESPRESSO}, has led to major advances in both exoplanet detection and atmospheric characterisation, with transmission spectroscopy becoming a cornerstone technique for probing exoplanet atmospheres. In transmission spectroscopy, starlight filtered through the planetary atmosphere during transit encodes wavelength-dependent opacity signatures that reveal its composition and structure. Broadband and narrowband studies provide different and complementary information (e.g. \citealt{Brogi2017}; \citealt{Pino2018}; \citealt{Khalafinejad2021}). From the ground, however, the Earth's atmosphere introduces absorption and scattering that contaminate the observed spectra. Without absolute flux calibration in high-resolution spectrographs (HRSs) the continuum level of the transmission spectrum cannot be directly recovered, preventing comprehensive broadband studies.

\par Previous work proposed the Rossiter--McLaughlin (RM) effect \citep{Holt1893Rotation,Rossiter1924,McLaughlin1924} as a possible solution to this challenge. During transit, a planet occults a portion of the rotating stellar surface, distorting the stellar line profiles and producing an apparent radial velocity (RV) shift \citep{Ohta2005}. Since the RM effect amplitude is proportional to the projected area of the occulted stellar disk regions and the apparent planetary radius is wavelength-dependent in the presence of an atmosphere, different wavelengths probe different apparent occulted areas \citep{Snellen2004,DiGloria2015}. As such, chromatic variations in the RM amplitude encode information on the planetary radius. When stellar lines do not overlap with planetary lines, their deformation reflects the behaviour of the continuum of the planetary atmosphere. Because the continuum level is inferred from the stellar line distortions rather than from the continuum flux of the spectra, this technique does not require absolute photometric calibration, making it robust against broadband telluric contamination, scintillation, and air-mass variations \citep{DiGloria2015}. It remains, however, affected by narrow telluric absorption lines that overlap with stellar features \citep{Casasayas2021}.

\par The RM effect has been widely used in the study of planetary orbital
architecture \citep{Triaud9,Triaud2018,Cegla2016b}. Its potential for atmospheric characterisation was first proposed by \citet{Snellen2004} for narrowband measurements and expanded by \citet{DiGloria2015} for broadband transmission spectra. For example, \citet{Santos2020} demonstrated the power of this technique, termed chromatic RM (CRM), by reproducing space-based results for HD~209458\,b \citep{sing2008detailing}, suggesting the presence of a broadened sodium absorption feature. Chromatic RM has also enabled the detection of Rayleigh scattering in HD~189733\,b \citep{DiGloria2015,Oshagh2020,Cristo2022,Cristo2024}. The implementation of CRM in an automated analysis framework, chromatic Rossiter--McLaughlin (CaRM; \citealt{Cristo2022}), has since facilitated systematic studies across multiple datasets.

\par \citet{EsparzaBorges2022} expanded on this by developing chromatic Doppler tomography (CDT, also known as chromatic line-profile tomography; \citealt{Borsa2016})\footnote{The code presented in \citet{EsparzaBorges2022} is also referred to as CHrOmatiC line prOfiLe tomogrAphy TEchnique (CHOCOLATE).} and reproduced the same space-based results for HD~209458\,b as done in \citet{Santos2020}. Their approach constructs a master-out cross-correlation function (CCF) from out-of-transit exposures, subtracts it from each in-transit CCF to obtain a residual CCF matrix, and compares this matrix to a forward model generated with SOAP (see Sect.~\ref{Sec.3}; \citealt{Boisse2012}; \citealt{Oshagh2013}) to retrieve the wavelength-dependent planetary-to-stellar radius ratio. Fitting proceeds sequentially: the CCF depth and the full width at half maximum (FWHM) are first constrained from the master-out with fixed limb-darkening coefficients, then held fixed while a Markov chain Monte Carlo (MCMC) fit to the residual CCF matrix alone retrieves the radius ratio together with the limb-darkening coefficients. In this paper, we further explore CDT, building on this framework with a revised fitting strategy and applying it to HD~209458\,b and HD~189733\,b, the latter for the first time.

\par HD~209458 is a G0V star hosting a transiting hot Jupiter with an orbital period of $P \approx 3.52$~days and a planet-to-star radius ratio of $R_p/R_\star \approx 0.120$ \citep{Southworth2010,Santos2020}. HD~189733 is a slightly active K-type star \citep{Gray2003} hosting a hot Jupiter with an orbital period of $P \approx 2.22$~days and $R_p/R_\star \approx 0.160$ \citep{Triaud9}. Both are among the most extensively studied transiting exoplanet systems, making them well-suited benchmarks for testing and comparing atmospheric characterisation techniques.

\par This paper is organised as follows. Section~\ref{Sec.T} goes over the targets and observational data. In Sect.~\ref{Sec.M} the methodological framework is described, with details on the modelling strategy provided in Sect.~\ref{Sec.3}. In Sect.~\ref{Sec.CaRM} we describe the implementation of CDT in CaRM. Section~\ref{Sec.4} presents validation tests and the results for both HD~209458\,b and HD~189733\,b. Section~\ref{Sec.5} provides a discussion, and Sect.~\ref{Sec.6} provides concluding remarks and future prospects.

\section{ESPRESSO observations: HD~209458\,b and HD~189733\,b}\label{Sec.T}

\par To perform this study, we applied the methodology described in this work to two well-studied hot Jupiter systems, HD~209458\,b and HD~189733\,b, both of which have established CRM analyses in the literature \citep{Santos2020,DiGloria2015,Oshagh2020,Cristo2022,Cristo2024}. HD~209458\,b serves as a benchmark, allowing us to validate our CDT approach against prior space-based and ground-based results of CRM and CDT. HD~189733\,b, to which CDT is applied here for the first time, provides a complementary case with its well-documented possible Rayleigh scattering signature, enabling a meaningful extension of the method to a distinct planetary regime.

\par HD~209458\,b was observed during two transit events using ESPRESSO \citep{Pepe2010SPIE,Pepe2021ESPRESSO}, a fibre-fed spectrograph at the Very Large Telescope (VLT) with spectral coverage spanning 380 to 788\,nm and a resolving power of 140\,000 for HR mode. These observations took place on 2019 July 19 and 2019 September 10 as part of the ESPRESSO consortium's Guaranteed Time Observations (GTO) programme 1102.C-0744 (PI: Francesco Pepe, University of Geneva). Multiple studies have examined this dataset using various methodologies, including CRM analysis by \citet{Santos2020}, high-resolution transmission spectroscopy focused on narrow line cores by \citet{Casasayas2020,Casasayas2021}, and CDT by \citet{EsparzaBorges2022}. The UT3 telescope was operated in HR21 mode with a 1\arcsec\ fibre and spatial binning factor of two, setting the exposure time to 175\,s. This configuration produced 89 exposures during the first transit and 85 during the second. The data were processed with ESPRESSO Data Reduction Software (DRS) version 1.3.0 and generated CCFs with a standard F9 mask. At slice 116 (wavelength near 580\,nm), an average signal-to-noise ratio (S/N) of 180 and 140 for the first and second transits was achieved, respectively, translating to RV uncertainties of $0.46\,\mathrm{m\,s^{-1}}$ and $0.50\,\mathrm{m\,s^{-1}}$.

\par HD~189733\,b was monitored during two transits with ESPRESSO on 2021 August 11 and 31 under GTO programme 1104.C-0350(T) (PI: Francesco Pepe, University of Geneva). Both observations were conducted using the UT1 telescope in HR21 mode. Previous analyses of these observations include work by \citet{Cristo2024} and \citet{Mounzer2025}, in which CRM was used. The first night yielded 41 transit spectra across 3\,h\,25\,min of integration time, while the second night produced 43 spectra spanning 3\,h\,35\,min. The data were reduced using the default ESPRESSO DRS version 3.3.0 and CCFs were calculated employing a K2 spectral mask. Near 580\,nm, the average S/N value was 176 and 162 for the respective nights, which translate to RV uncertainties of $\approx 0.34\,\mathrm{m\,s^{-1}}$ for both observations.

\par ESPRESSO provides two versions of the reduced data: one in which the sky background spectrum, recorded simultaneously via a second fibre, was subtracted from the stellar spectra (SKYSUB), and one in which it was not. Although sky subtraction can, in principle, reduce background emission contamination, earlier studies did not find significant differences between the two datasets for these targets \citep{Santos2020,EsparzaBorges2022}. We therefore adopt the SKYSUB data for consistency with previous work. The optical architecture of ESPRESSO, specifically its image slicer design, produces each order twice, resulting in 170 chromatic `slices' in total \citep{Santos2020,Pepe2021ESPRESSO}.

\section{Chromatic Doppler tomography}\label{Sec.M}

\par Chromatic Doppler tomography leverages the full information content of the CCF profiles during transit, directly modelling their time- and wavelength-dependent distortions rather than compressing them into a single RV value via a Gaussian fit as in CRM. This offers both increased sensitivity and a more physically grounded interpretation of chromatic transit signals, since it retains information about line profile shape across the full velocity range. Building on the framework of \citet{EsparzaBorges2022}, we developed an improved implementation of the CDT in which several steps were revised based on the validation tests described in Sect.~\ref{tests_section}. The method constructs a residual CCF matrix, which is subsequently compared with a forward model to retrieve the wavelength-dependent planetary radius.

\par During transit, the RM effect manifests as an anomaly superimposed on the stellar RV curve. Since the Keplerian motion of the host star and the systemic velocity produce RV variations far larger than the RM signal, they must be removed before any CCF distortions can
be studied. Following \citet{DiGloria2015}, each CCF is shifted into the stellar rest frame by subtracting a linear fit to the out-of-transit RV measurements, rather than a Keplerian model directly as adopted by \citet{EsparzaBorges2022}, in order to account for night-to-night offsets in the apparent
systemic velocity arising from stellar activity, telluric contamination, or other observing conditions.

\par After RV correction, the CCFs are normalised to compensate for the
absence of absolute flux calibration in ESPRESSO observations. Since the
wings of the CCF are largely unaffected by the transit signal, they serve
as a natural continuum reference. Following \citet{EsparzaBorges2022}, a second-order polynomial is fitted to asymmetrically defined continuum sections, mitigating contamination from CCF wing asymmetries. Each CCF is then divided by its fitted polynomial to produce a normalised profile.

\begin{figure*}[!tbp]
    \centering
    \includegraphics[width=0.4\textwidth]{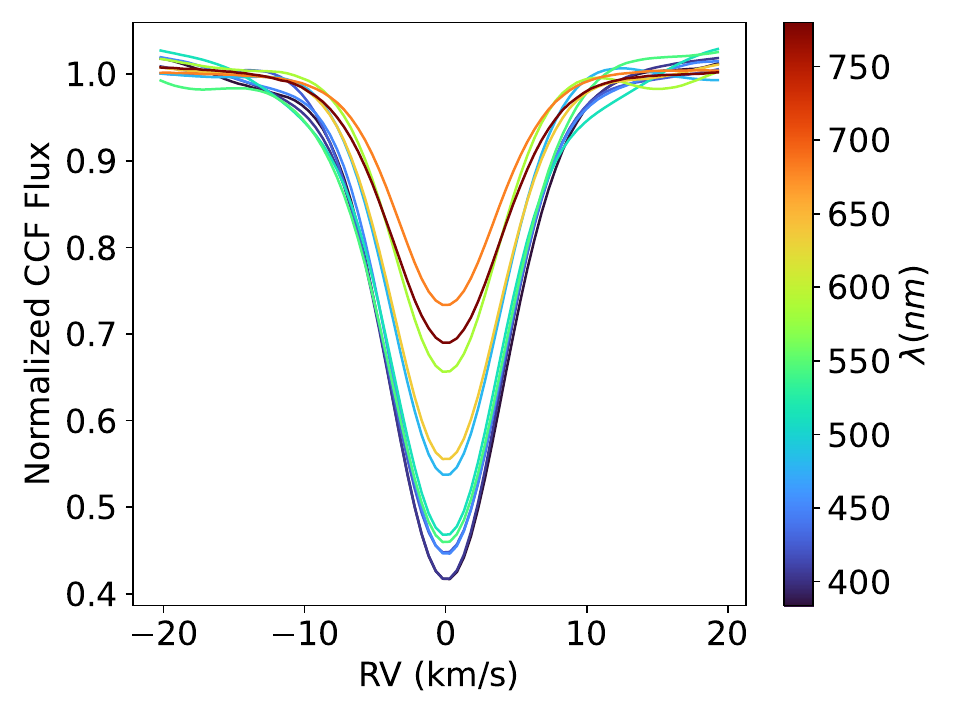}
    \includegraphics[width=0.4\textwidth]{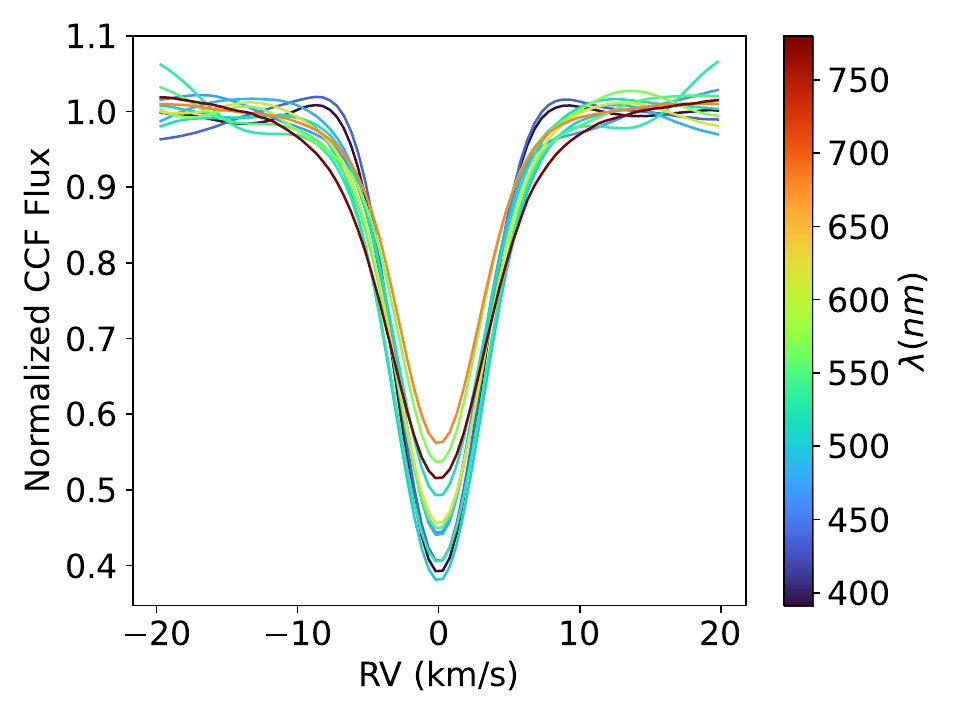}
    \caption{Master-out examples for the central wavelength of every other defined bin (in nm) (see Appendix~\ref{TSB}) for the first night of observations of HD~209458\,b (left) and second night of observations for HD~189733\,b (right).}
    \label{MO EX}
\end{figure*}

\begin{figure*}[!tbp]
    \centering
    \includegraphics[width=0.36\textwidth]{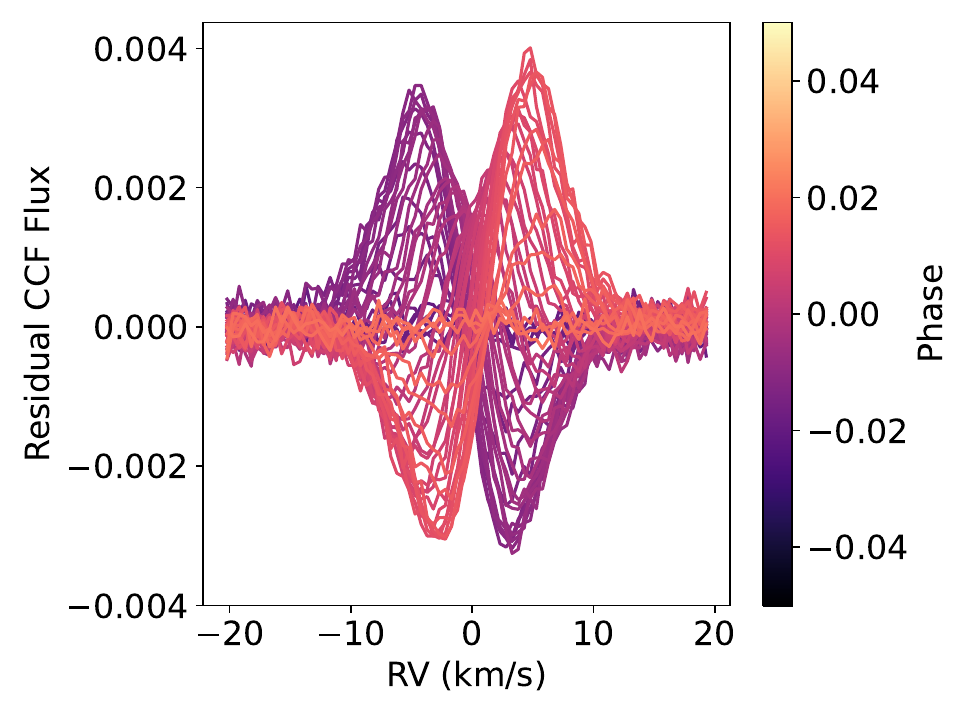}
    \includegraphics[width=0.36\textwidth]{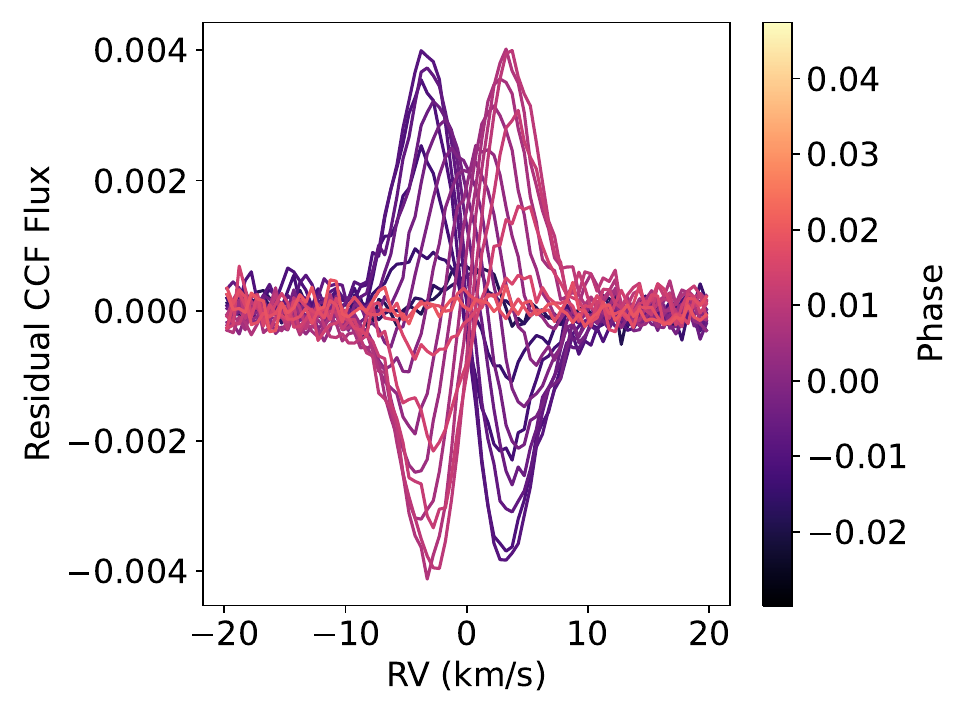}
    \includegraphics[width=0.36\textwidth]{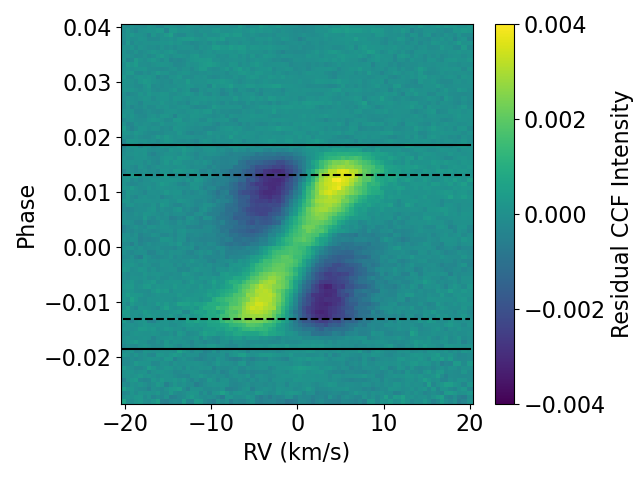}
    \includegraphics[width=0.36\textwidth]{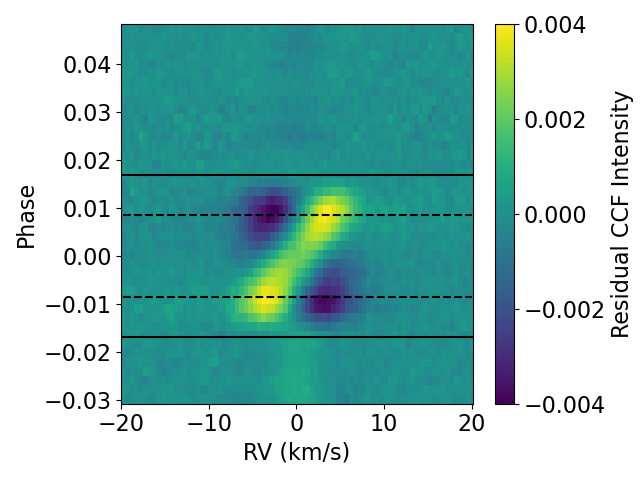}
     \caption{Residual CCFs (top) and residual CCF matrix (bottom) for the first night of HD~209458\,b observations (left) in white light and the second night of HD~189733\,b observations in white light (right). The solid black lines correspond to the beginning and end of transit, and the dashed lines correspond to the end of ingress and beginning of egress.}
    \label{RMC both WL}
\end{figure*}

\par The third step is to linearly interpolate the normalised CCFs onto a new common RV grid. The RV shift applied in the first step displaces each CCF by a different amount, so after correction the CCFs no longer share a common velocity axis. Unlike \citet{EsparzaBorges2022}, who adopted a fixed grid spanning $-20$ to $20~\mathrm{km\,s^{-1}}$, the shared grid used here spans the overlapping velocity range (maximum minimum and minimum maximum velocities) across all shifted CCFs, maintaining the native ESPRESSO resolution of $0.5\,\mathrm{km\,s^{-1}}$.

\par The master-out CCF is constructed by computing the weighted mean of all out-of-transit CCFs (weights $w_i \propto 1/\sigma_i^2$), rather than the unweighted average adopted by \citet{EsparzaBorges2022}, providing a high signal-to-noise representation of the intrinsic stellar CCF. Figure~\ref{MO EX} shows the master-out CCFs per wavelength bin for the first night of HD~209458\,b and the second night of HD~189733\,b (the other nights are present in Fig.~\ref{MO EX 2}). The central region resembles a Gaussian profile, though asymmetries persist in the wings regardless of normalisation and are noticeably stronger for HD~189733\,b across the full CCF profile. This is a K2 star \citep{Gray2003} and, similar to the Sun, is expected to have surface granulation and be more strongly impacted by activity \citep{Dumusque2021}.

\par Following \citet{EsparzaBorges2022}, the residual CCF matrix is obtained by subtracting the master-out CCF from each individual in-transit CCF. Rather than removing the stellar contribution entirely, this subtraction isolates the induced distortion of the stellar line-profiles, revealing the distortion imprinted by the transiting planet. The residual CCF matrix thus represents a chronological sequence of these distortions for each wavelength bin.

\par Figure~\ref{RMC both WL} shows the residual CCFs (top) and residual CCF matrix (bottom) for the first night of HD~209458\,b observations for the white light (left) and the same for the second night of HD~189733\,b observations for the white light (right), with the rest of the nights shown in Fig.~\ref{RMC both WL 2}. During transit, the planet sequentially occults different portions of the rotating stellar surface, blocking light from a localised region at a specific velocity at each orbital phase. This produces an antisymmetric residual profile: the blocked stellar light creates a positive lobe where absorption is reduced, flanked by a negative lobe from the distortion of the surrounding line profile. As the transit progresses, this feature migrates across the velocity axis from the limb rotating towards the observer (negative RV) to the limb rotating away (positive RV), tracing a diagonal trajectory in the matrix and signalling a well-aligned system. The symmetry, slope, and amplitude of this feature encode the projected stellar rotation rate and the transit geometry.

\par To construct uncertainties, we performed error propagation for the master-out CCF (see \citealt{Eduardo2025}). Uncertainties on the residual CCF matrix were estimated from the standard deviation of the propagated errors in the out-of-feature wings of the interpolated, normalised CCF map, independently computed for each wavelength bin, following the approach of \citet{EsparzaBorges2022}.

\par Our primary objective is to investigate the chromatic variation of the planetary radius ratio, $R_{\mathrm{p}}/R_{\star}$. To do so, all preceding steps were independently performed for each wavelength bin and each night, yielding a separate residual CCF matrix per bin per night. Following \citet{EsparzaBorges2022}, for each bin, the CCF time series was constructed by averaging the CCFs from all spectral slices within that bin across all observational epochs and orbital phases, with bin definitions provided in Appendix~\ref{TSB}. Adjacent wavelength bins exhibit overlap due to the natural characteristics of échelle spectrographs such as ESPRESSO, where dispersion and cross-dispersion effects cause spectral orders to overlap slightly \citep{Pepe2021ESPRESSO}. For HD~189733\,b, we adopted binning similar to \citet{Cristo2024}, though we merged bins with excessive noise, resulting in merged bins at slices [112, 117] (corresponding to 541--559\,nm) and [128, 135] (corresponding to 596--620\,nm). For HD~209458\,b, we followed the binning scheme of \citet{Santos2020}, as \citet{EsparzaBorges2022} identified telluric contamination in the 725\,nm bin, exhibiting systematic deviations.

\par For HD~189733\,b, we used 40 and 43 spectra for the first and second nights, respectively, with 19 spectra obtained during transit for each night. For HD~209458\,b, we used 85 and 89 spectra for the first and second nights, respectively, with 47 in-transit spectra for each night. One observation from the first night of HD~189733\,b was excluded from the analysis due to anomalously low S/N.

\subsection{SOAPv4: Spot Oscillation And Planet}\label{Sec.3}

\par SOAP is a publicly available simulation tool originally designed to model the impact of stellar activity on RV time series \citep{Boisse2012}. Over successive versions, its capabilities were extended to include the effects of an orbiting planet on both occulted and unocculted stellar regions \citep{Oshagh2013}, allowing simultaneous modelling of photometric light curves, the RM effect, and Keplerian motion, with further developments introduced in later iterations \citep{Dumusque2014,Akinsanmi2019}. \citet{EsparzaBorges2022} employed SOAP3.0. In this work, we employed SOAPv4 \citep{Cristo2025}, the latest version of the code, which additionally offers the capability to model differential rotation and convective blueshift. It can model time-series of spectra, from which planet-occulted line distortion signals (POLDSs) can be studied, and its wavelength-dependent contrast preservation enables a detailed treatment of chromatic effects on radial-velocity measurements and their impact on transmission spectra.

\par In these simulations, the stellar disk is projected onto a $600 \times 600$ pixel grid, which provides sufficient spatial resolution to accurately capture velocity variations across the stellar disk while maintaining reasonable computational speed. The flux contribution of each pixel is determined by a quadratic limb-darkening law, and the total integrated flux at each time step is computed by summing over all pixels. When we have a transiting planet, the flux of occulted cells is set to zero. The integrated CCF is simulated by summing all the pixel elements inside the stellar grid. The elements of this grid are modelled by a Gaussian profile characterised by a depth and FWHM, with each pixel's CCF Doppler-shifted according to its position on the stellar disk to account for solid-body rotation. The integrated CCF is then obtained as the flux-weighted sum of all pixel CCFs.

\begin{figure}[!htbp]
    \centering
    \includegraphics[width=0.75\columnwidth]{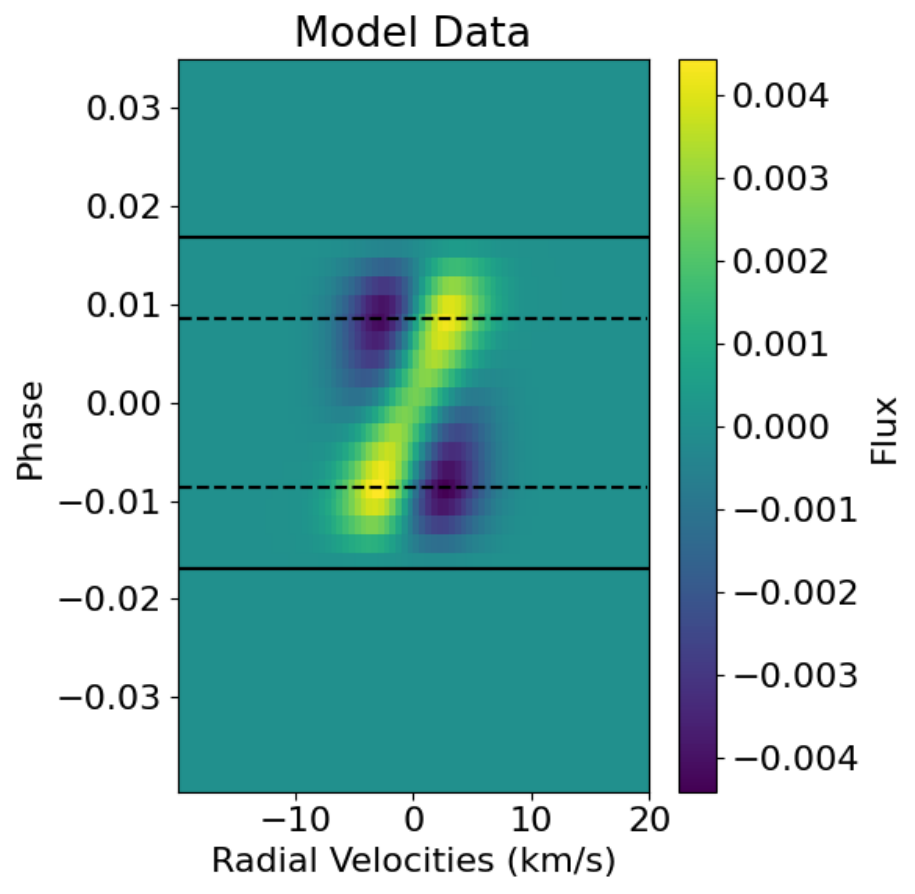}
    \caption{Model residual CCF matrix computed with the SOAPv4 representation. The solid black lines correspond to beginning and end of transit. The dashed lines correspond to end of ingress and beginning of egress.}
    \label{Model M}
\end{figure}

\par The simulation inputs are organised as follows. The stellar, orbital, and system parameters adopted as inputs to SOAPv4 are listed in Tables~\ref{tab:HD1 Parameters} and~\ref{tab:HD2 Parameters}. The CCF depth and FWHM were determined through a simultaneous fit to the observed master-out CCF of the corresponding wavelength bin. The instrumental resolving power was set to 140\,000, consistent with ESPRESSO observations in HR21 mode.

\par To generate chromatic CCF time series, quadratic limb-darkening coefficients for each wavelength bin were derived using the LDTK\footnote{Limb Darkening Toolkit.} package \citep{Parviainen2015} via its MCMC functionality. Stellar parameters and their uncertainties were used as inputs alongside the wavelength ranges corresponding to the observational bins.

\par In the absence of stellar surface inhomogeneities in our model, the out-of-transit CCF is constant in time, so a single out-of-transit CCF serves as the model master-out, unlike the observational case where a weighted average over multiple exposures is required to average down instrumental noise and variability. The model residual CCF matrix is obtained by subtracting this out-of-transit CCF from the entire CCF time series, after which both the model residual CCF matrix and the model master-out are interpolated onto the same RV grid as the observed data. Figure~\ref{Model M} represents an example of a model residual CCF matrix.

\subsection{Fitting}

\par In the previous work of \citet{EsparzaBorges2022}, the fitting proceeded in two stages. First, the CCF depth and FWHM input to SOAP were obtained through an initial fit of the master-out using a $\chi^2$ minimisation, with the limb-darkening coefficients held fixed to the LDTK package values for this step only. In the second stage, these depth and FWHM values were held fixed in SOAP while an MCMC fit was performed on the residual CCF matrix. In this fit, the limb-darkening coefficients were left free and retrieved jointly with the planetary-to-stellar radius ratio $(R_{\mathrm{p}}/R_{\star})^2$.

\par Our approach diverges from this methodology to account for the influence of limb darkening on the CCF shape. Rather than retrieving the limb-darkening coefficients as free parameters, we fixed them to the wavelength-dependent values computed by the LDTK package for each bin throughout the fitting procedure. We then performed a simultaneous MCMC fit of both the master-out CCF and the residual CCF matrix, with three free parameters: the CCF depth, the FWHM, and the planetary-to-stellar radius ratio $(R_{\mathrm{p}}/R_{\star})^2$. Other parameters remained fixed to the values in Tables~\ref{tab:HD1 Parameters}
and~\ref{tab:HD2 Parameters}.

\par We performed the fitting using the affine-invariant MCMC ensemble sampler \citep{Goodman2010} implemented in the Python package \texttt{emcee} \citep{ForemanMackey2013}. We employed ten walkers with initial parameter values randomly drawn from the prior distributions (see Table~\ref{Priors Tab}). Each walker underwent a burn-in phase of 1000 steps followed by 1500 production steps, yielding a total of 15\,000 samples. The log-likelihood function was constructed by comparing the observed master-out and residual CCF matrix to the SOAP model predictions. We estimated the best-fit values by identifying the maximum-likelihood solution.

\begin{table}[!htbp]
\centering
\small
\caption{Uniform priors for the fitted parameters for both systems.}
\begin{tabular}{lc}
\hline
\hline
\multicolumn{2}{c}{HD~189733\,b} \\
\hline
Parameter & Prior \\
\hline
$R_{\mathrm{p}}/R_{\star}$ & $\mathcal{U}(0.14,0.20)$ \\
Depth (normalised) & $\mathcal{U}(0.3,0.8)$ \\
FWHM (km\,s$^{-1}$) & $\mathcal{U}(3,9)$ \\
\hline
\multicolumn{2}{c}{HD~209458\,b} \\
\hline
Parameter & Prior \\
\hline
$R_{\mathrm{p}}/R_{\star}$ & $\mathcal{U}(0.115,0.14)$ \\
Depth (normalised) & $\mathcal{U}(0.3,0.8)$ \\
FWHM (km\,s$^{-1}$) & $\mathcal{U}(6,9)$ \\
\hline
\end{tabular}
\tablefoot{Parameters are the planetary-to-stellar radius ratio, normalised CCF depth, and FWHM.}
\label{Priors Tab}
\end{table}

\par The priors used for $R_P/R_{\star}$ for HD~189733\,b in this work are wider than those used in \citet{Cristo2024}, $\mathcal{U}(0.14,0.17)$. Compared to \citet{EsparzaBorges2022}'s priors of $\mathcal{U}(0.1,0.2)$, our priors are slightly smaller but less informative than the Gaussian priors used in \citet{Santos2020}. The prior ranges for depth and FWHM are provided in Table~\ref{Priors Tab} and were determined through preliminary testing to ensure adequate parameter space coverage while maintaining computational efficiency.

\par This CDT implementation was integrated into the CaRM framework, which now enables the automatic determination of convergence criteria, step counts, and burn-in durations. The next section gives a brief overview on how CaRM works and how it can be used. 

\section{CaRM}\label{Sec.CaRM}

\par The broadband Chromatic Rossiter–McLaughlin (CaRM\footnote{\url{https://github.com/EduardoCristo/CaRM}}) code is a computational framework designed to retrieve exoplanet transmission spectra by exploiting the wavelength dependence of the RM effect. CaRM has been successfully applied to multiple planets, including HD~189733\,b \citep{Cristo2022,Cristo2024}, HD~209458\,b \citep{Santos2020}, and WASP-127b \citep{Cristo2022}. In this work, we extend CaRM's functionality by implementing CDT technique, enabling transmission spectrum retrieval from line profile deformations rather than solely from RV anomalies.

\par CaRM is implemented in Python3 and Cython3, utilising standard scientific libraries including NumPy and SciPy. The framework accepts CCF files from instruments such as HARPS or ESPRESSO, or custom text formats. Users define wavelength bins by specifying spectral order or slice ranges via a configuration file that also sets the RM model, stellar and orbital parameters, limb-darkening law, and sampling priors. For parameter inference, CaRM supports two optional sampling strategies: MCMC sampling via \texttt{emcee} \citep{ForemanMackey2013}, or dynamic nested sampling via \texttt{Dynesty} \citep{Speagle2020,Koposov2022}.

\par For RM modelling, CaRM offers analytical models including ARoME \citep{Boue2013} and the \citet{Ohta2005} implementation from PyAstronomy, as well as SOAP. All models require wavelength-dependent limb-darkening coefficients computed via the LDTK toolkit using PHOENIX intensity spectra \citep{Husser2013}.

\par The CDT implementation within CaRM is enabled via the \texttt{RM} configuration flag when the SOAP model is selected. This mode requires the RV grid, residual CCF matrix, master-out CCF with uncertainties, and observation times Barycentric Julian Date (BJD) as inputs. Rather than relying on radial velocities extracted from Gaussian fits, the code simulates a time series of CCFs to match the observations directly, from which both the master-out and residual CCF matrix are constructed and compared with their observed counterparts. This approach allows users to simultaneously fit stellar parameters -- such as rotation and convective blueshift -- alongside the planetary radius ratio, using the full information content of the CCF profiles.

\par MCMC fitting proceeds in two phases: a burn-in phase to explore parameter space and reach the high-likelihood region, followed by a production phase to build posterior distributions. Chromatic RM implements automatic convergence criteria \citep{ForemanMackey2013}: a chain converges when each walker completes 50 times the burn-in duration and the burn-in time stabilises (variation $<1\%$). The integrated autocorrelation time is estimated to ensure convergence before computing final posteriors. It is possible to define a limit of steps and samples, thereby ensuring convergence. In this work, we defined it as limited to the configuration described in the previous section.

\par With CDT implemented, CaRM enables more accurate retrievals of planetary radii across wavelengths. This is particularly important for rapidly rotating host stars or when high spectral resolution data are available. 

\section{Results}\label{Sec.4}

\subsection{Injection-recovery tests}\label{tests_section}

\par To verify the robustness and reliability of the CDT implementation, several validation tests were conducted. The three key parameters constrained are the planetary-to-stellar radius ratio $R_{\mathrm{p}}/R_{\star}$, the CCF depth, and FWHM. The underlying hypothesis is that the observed master-out CCF can serve as a constraint on the integrated stellar CCF simulated by SOAP rather than directly on the per-pixel CCF profiles. Since the master-out represents the flux-weighted sum of all pixel contributions, fitting it alongside the residual CCF matrix simultaneously constrains the global stellar line shape parameters (depth and FWHM) used to construct the model. Since the depth and FWHM define the shape of this simulated profile and the amplitude of the transit residuals scales with the planetary radius, a simultaneous fit of both the master-out and the residual CCF matrix could, in principle, introduce degeneracies between the stellar CCF shape parameters and the retrieved $R_{\mathrm{p}}/R_{\star}$.

\par Three artificial residual CCF matrices were created with known input parameters: depth $= 0.6907$, FWHM $= 7.131\,\mathrm{km\,s^{-1}}$, and three different radius ratios ($R_{\mathrm{p}}/R_{\star} = 0.155$, $0.157$, and $0.1602$), chosen as representative values broadly consistent with those obtained for HD~189733\,b, with the radius ratios spanning a plausible range around the literature value of $R_{\mathrm{p}}/R_{\star} \approx 0.1602$ \citep{Triaud9}. We then performed fits using two approaches: (1) fitting the three free parameters using only the residual CCF matrix as the likelihood constraint (RCM-only), and (2) fitting the same three parameters using both the residual CCF matrix and the master-out simultaneously as joint likelihood constraints (RCM+MO). Results are presented in Table~\ref{tab:validation}.

\par While the retrieved values for $R_{\mathrm{p}}/R_{\star}$, depth, and FWHM are reasonably accurate in both approaches, the errors nearly double when fitting only the residual CCF matrix. This demonstrates that simultaneously fitting the master-out is essential not only for accurately constraining the CCF depth and FWHM but also for improving the precision of the $R_\mathrm{p}/R_\star$ measurement. In the simulated data, errors are propagated analytically from the input CCF profiles. The typical error on the master-out ranges from 0.25\% to 0.5\% of its peak value, while the residual CCF matrix exhibits a consistent error of approximately 0.00015 in normalised flux units, with enhanced scatter during ingress and egress.

\par
\begin{figure}[!htbp]
    \centering
    \includegraphics[width=0.8\columnwidth]{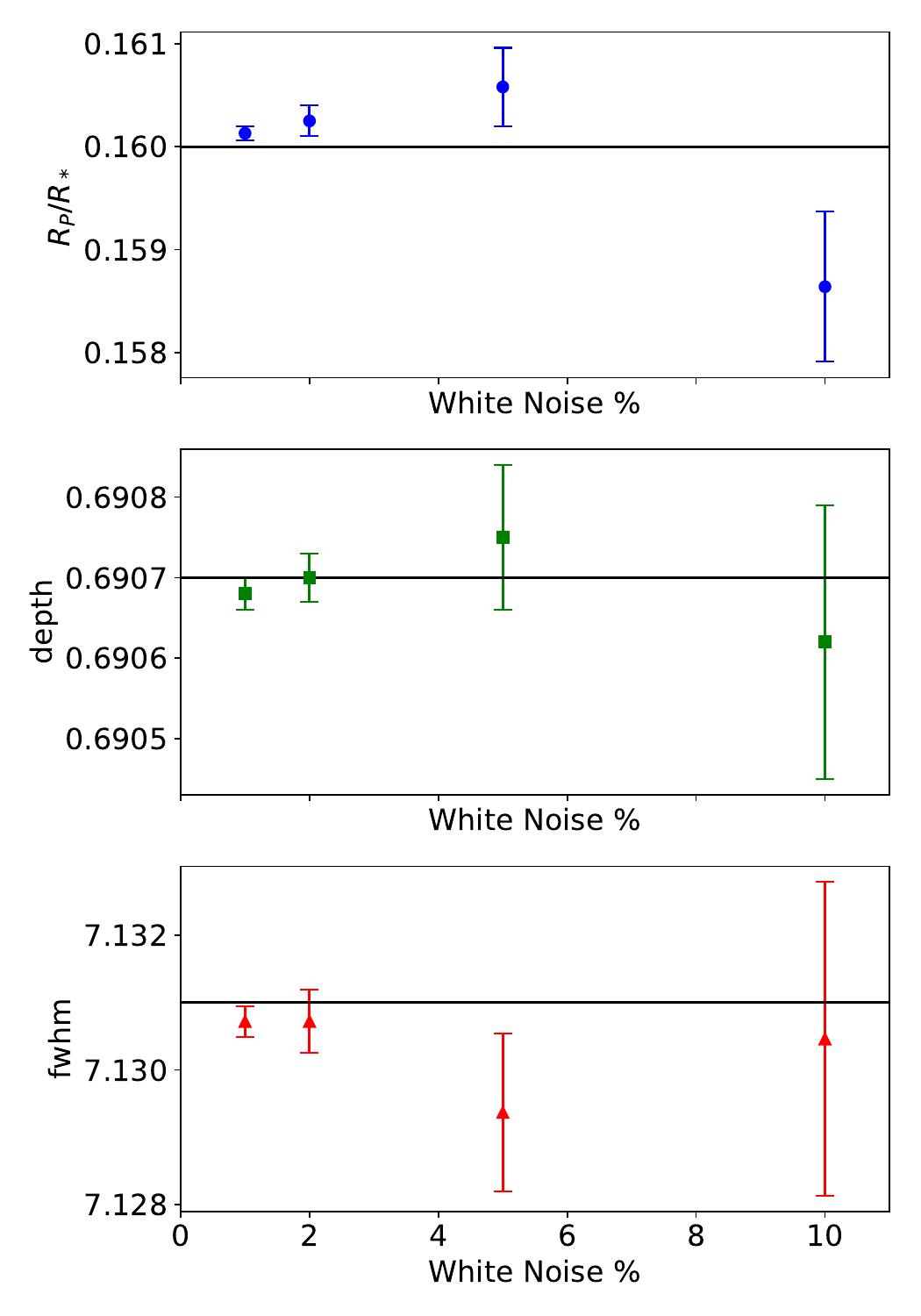}
    \caption{White noise sensitivity tests: Retrieved values of $R_{\mathrm{p}}/R_{\star}$ (top), depth (middle), and FWHM (bottom) as a function of added noise level.}
    \label{WN Test}
\end{figure}

 We also investigated the impact of observational noise on parameter retrieval using the residual CCF matrix and the
master-out simultaneous fitting mode. Four artificial RM signals were generated with Gaussian white noise at levels of 1\%, 2\%, 5\%, and 10\% of the flux, using $R_{\mathrm{p}}/R_{\star} = 0.160$ and the previously adopted depth and FWHM values. The results are shown in Fig.~\ref{WN Test}. At low noise levels, all three parameters are recovered compatibly with the injected values, and the uncertainty on the retrieved parameters increases with noise, as expected. The CCF depth is robustly retrieved across all noise levels. The FWHM retrieval is generally reliable, though at 5\% noise the recovered value falls outside the 1$\sigma$ error bars, remaining consistent within 2$\sigma$. The planetary radius ratio is the most sensitive parameter to noise: it is recovered within 1$\sigma$ uncertainties at 1\% and 2\%, but falls outside the 1$\sigma$ error bars at noise levels of 5\% and above, remaining consistent within 2$\sigma$ in all cases. These results suggest that while the simultaneous fit is robust for typical observational noise levels, the precision of the $R_\mathrm{p}/R_\star$ retrieval degrades at high noise regimes, though the true value remains recoverable within 2$\sigma$ throughout.

\par Additionally, during the development of the CDT pipeline, we identified that the normalisation of the CCFs has a significant impact on the reliability of the $R_{\mathrm{p}}/R_{\star}$ posterior distributions. A bimodal distribution was found in certain wavelength bins, which was traced back to asymmetries in the CCF wings amplified in the master-out due to the combination of multiple exposures at higher S/N. We additionally found that propagating uncertainties through the normalisation procedure yields larger-than-expected errors, causing the CCF wings to be over-weighted in the fit and further amplifying the impact of these asymmetries.

\par While normalisation was initially performed by dividing the CCF by the continuum value obtained from a Gaussian fit, both issues were resolved by adopting a polynomial fit to asymmetrically defined wings ($-20 < \mathrm{RV} < -10\,\mathrm{km\,s^{-1}}$ and $11 < \mathrm{RV} < 14\,\mathrm{km\,s^{-1}}$) for normalisation, as previously described, and by using the standard deviation of the CCF wings as the uncertainty estimate. The asymmetric window selection follows \citet{EsparzaBorges2022}. They employed a similar approach to mitigate anomalies in the CCF continuum for certain slices, which may be related to humps caused by blended lines \citep{Lafarga2020}. The improvement in the posterior distributions after adopting this approach is illustrated in Fig.~\ref{GAUSS+PA TE}.

\subsection{HD~209458\,b: Transmission spectrum}

\par Figure~\ref{HD2A} presents the observed residual CCF matrices, the best-fit models, and the residuals for three representative wavelength bins of HD~209458\,b from the second night: white light, a blue bin [16,23]], and a red bin [128,135]. The residuals are broadly consistent with noise across all three cases, with a standard deviation of $1.18 \times 10^{-3}$ compared to a mean error bar of $7.94 \times 10^{-4}$, indicating that they are approximately $1.5\times$ the expected photon noise level, likely reflecting low-level systematics or stellar variability not captured by the model.

\begin{figure*}[!tbp]
    \centering
    \includegraphics[width=0.42\textwidth]{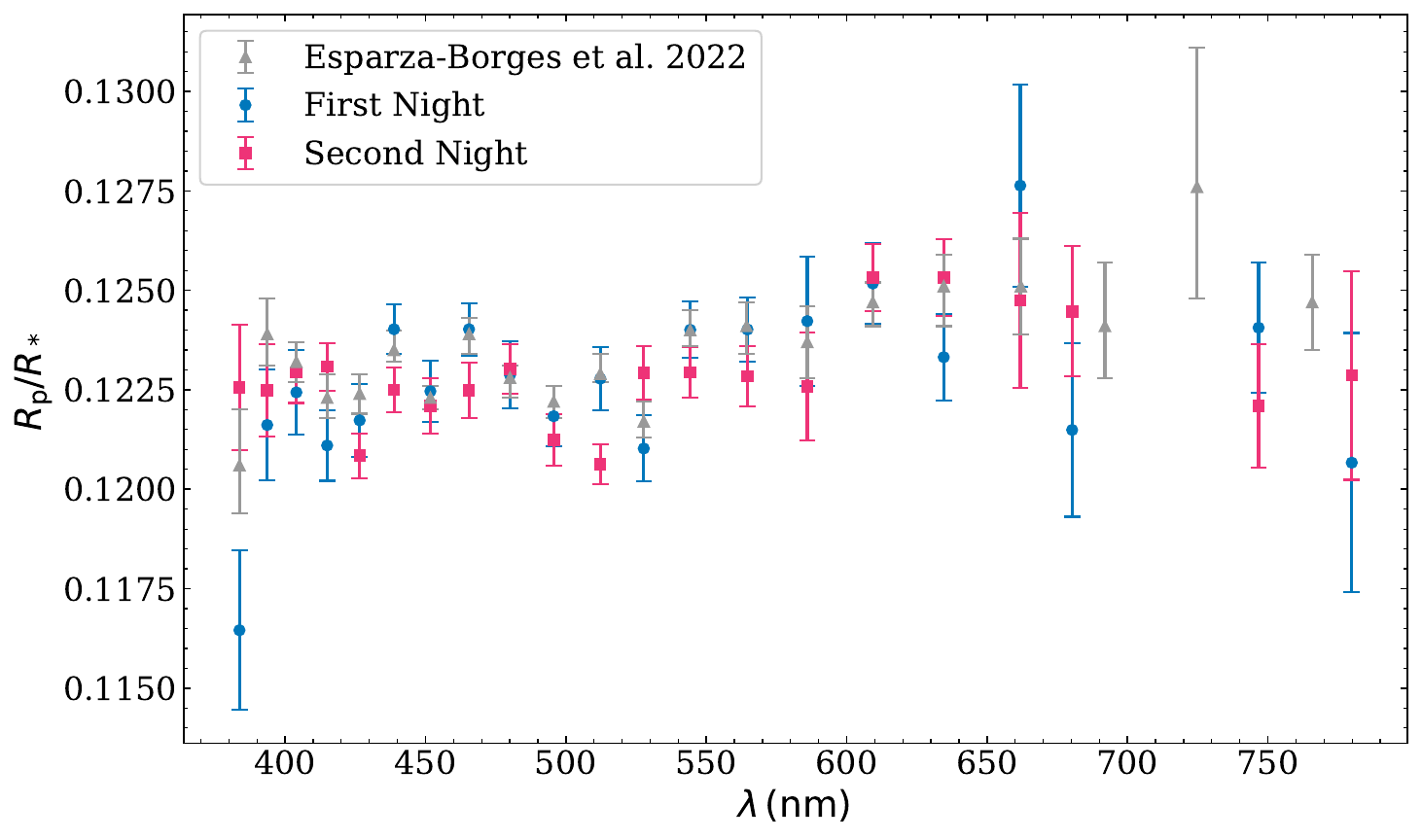}
    \includegraphics[width=0.42\textwidth]{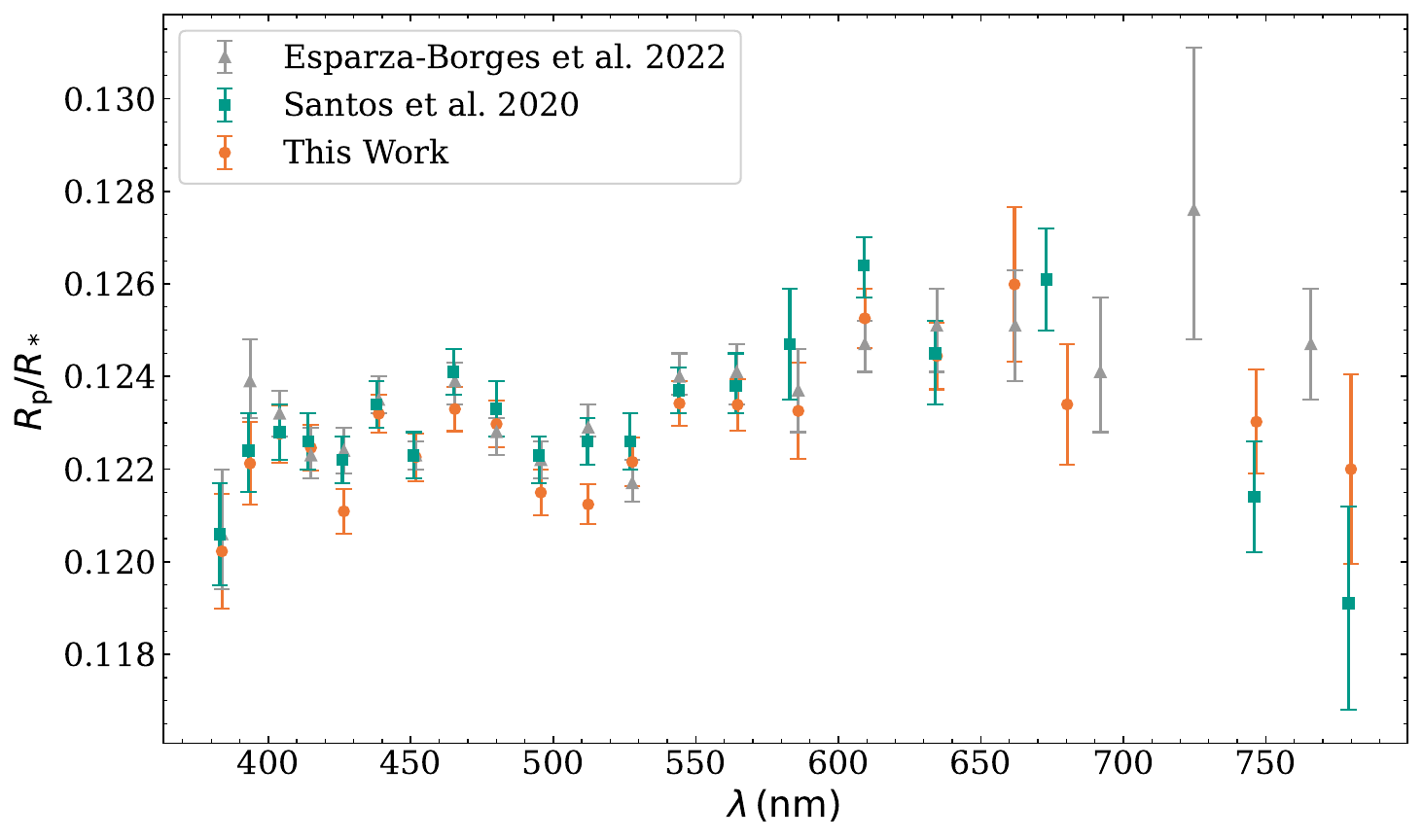}
    \caption{Transmission spectrum of HD~209458\,b. Left: First night (blue circles) and second night (pink squares), compared with the results from \citet{EsparzaBorges2022} (grey triangles, CDT). Right: Combined retrieval of both nights (orange circles), compared with the results from\citet{EsparzaBorges2022} (grey triangles, CDT) and \citet{Santos2020} (teal squares, CRM).}
    \label{HD2 - Final}
\end{figure*}

\par Figure~\ref{HD2 - Final} shows the retrieved transmission spectrum for HD~209458\,b compared with previous ESPRESSO studies: \citet{EsparzaBorges2022} using CDT (grey triangles) and \citet{Santos2020} using CRM (teal squares). The left panel displays results from the first (blue circles) and second (pink squares) nights individually, while the right panel shows their combined retrieval (orange circles). The retrieved values of $R_{\mathrm{p}}/R_{\star}$ are provided in Table~\ref{tab:HD2 Bins}. Following common practice \citep{DiGloria2015,Oshagh2020,Santos2020}, we introduce an offset when comparing our results with other studies. This offset is determined by aligning the second bin of the transmission spectra.

\par The vertical offsets applied were: $+0.003$ for the first night, $+0.006$ for the second night, and $+0.003$ for the combined retrieval. The two nights are broadly consistent within uncertainties, although the second night exhibits slightly larger scatter at some wavelengths. The combined retrieval spectrum produces smaller uncertainties and a smoother profile, suggesting that systematic noise is not dominant and that combining nights increases robustness.

\par Although the same fixed stellar and orbital parameters were adopted as in \citet{EsparzaBorges2022} (e.g. $P_{\rm rot}$, $R_\star$, and $i_\star$), an offset is still applied when comparing our results to theirs. This is consistent with \citet{EsparzaBorges2022}'s own acknowledgement that the absolute $R_{\mathrm{p}}/R_{\star}$ zero-point retrieved via SOAP forward modelling is arbitrary and can depend on methodological choices such as the fitting strategy, while the relative, wavelength-dependent shape of the transmission spectrum remains robust and directly comparable. Additionally, the CCFs analysed in both studies were reduced with different DRS versions (\citet{EsparzaBorges2022} uses 2.2.8).

\par Uncertainties are larger at shorter wavelengths ($\sim380$--$420$~nm) due to reduced ESPRESSO efficiency and throughput at blue wavelengths, resulting
in lower S/N, decrease towards $500$--$650$~nm where instrument throughput is highest, and increase again beyond $\sim 720$~nm due to telluric absorption and reduced detector sensitivity. The bin at $\sim 750$~nm shows significant contamination, as previously noted by \citet{EsparzaBorges2022}.

\par Both nights and the combined retrieval show a mild upward slope in $R_{\mathrm{p}}/R_{\star}$ from $\sim 450$~nm to $\sim 650$~nm, with a superimposed bump near $\sim 480$~nm that is more pronounced in the first night and slightly shifted in the second. Beyond $\sim 720$~nm, scatter increases and atmospheric interpretation becomes uncertain due to telluric residuals. This spectrum exhibits a steeper decline at redder wavelengths than \citet{EsparzaBorges2022}, showing better alignment with the CRM results of \citet{Santos2020}. However, in this red portion of the spectrum, \citet{EsparzaBorges2022} adopted a different wavelength binning from the one used here, which follows \citet{Santos2020}. Part of the discrepancy may therefore reflect this difference in bin definition rather than the retrieval method alone.

\par The combined retrieval values for white-light $R_{\mathrm{p}}/R_{\star}$ are: first night $0.12571 \pm 0.00125$, second night $0.12585 \pm 0.00103$, and combined $0.12583 \pm 0.00079$. The excellent agreement between nights demonstrates the robustness of CDT for atmospheric characterisation of HD~209458\,b and coherence in implementations.

\subsection{HD~209458\,b: Atmospheric retrieval with PLATON}

\par To constrain the atmospheric composition of HD~209458\,b, we performed an atmospheric retrieval using PLATON \citep{Zhang2019, Zhang2020}. The species combinations follow those of \citet{Santos2020}, whose CRM results show better agreement with our transmission spectrum than the CDT analysis of \citet{EsparzaBorges2022}. We additionally tested models including NH$_3$ and H$_2$O, motivated by the fact that these models are favoured by \citet{EsparzaBorges2022}; however, since both molecules exhibit negligible opacity in the visible and are primarily detectable in the infrared \citep{MacDonald2017, Giacobbe2021}, we did not expect them to perform well in this wavelength regime.

\par Ten atmospheric models were tested, all assuming a hydrogen-helium dominated atmosphere with eight free parameters: planetary radius at 1~bar ($R_{\mathrm{p}}$), isothermal temperature ($T$), stellar radius ($R_{\star}$), planetary mass ($M_{\mathrm{p}}$), cloud-top pressure (log~$P_{\mathrm{cloud}}$), Rayleigh scattering enhancement factor (log~$f_{\mathrm{scatt}}$), metallicity (log~$Z$), and an error scaling factor. Priors were set following \citet{Santos2020}: Gaussian priors for $R_{\star}$ ($\sigma = 0.02~R_{\odot}$) and $M_{\mathrm{p}}$ ($\sigma = 0.04~M_{\mathrm{Jup}}$) and uniform priors for all remaining parameters. The tested models included single-species models (Na, TiO, VO, H$_2$O, NH$_3$), two-species combinations (Na+VO, Na+TiO), a three-species model (Na+TiO+VO), and multi-species combinations motivated by \citet{EsparzaBorges2022} (NH$_3$+H$_2$O+Na and NH$_3$+H$_2$O+Na+TiO). Each model was sampled with MCMC using 50 walkers and 20\,000 steps, with credible intervals constructed from the posterior at the 1$\sigma$ and 2$\sigma$ levels.

\par Model comparison used the Bayesian information criterion \citep[BIC;][]{Schwarz1978}, which penalises model complexity to prevent overfitting. The BIC is defined as $\mathrm{BIC} = -2\ln\hat{\mathcal{L}} + k\ln n$, where $\hat{\mathcal{L}}$ is the maximum likelihood, $k$ is the number of free parameters, and $n$ is the number of data points. Following \citet{KassRaftery1995}, a BIC difference $<$ 2 indicates weak evidence against a model, 2--6 positive evidence, 6--10 strong evidence, and $>$10 very strong evidence against it relative to the best-fitting model.
\par Figures~\ref{fig:platon_fits_vis} and~\ref{fig:platon_fits_nir} show the best-fit models, and Table~\ref{tab:model_comparison} presents the full comparison. The `Na+TiO' model is preferred with the highest log-likelihood (65.87) and lowest BIC ($-105.38$), suggesting that TiO and Na are the most likely opacity sources in the visible. `TiO only' (BIC $= -104.57$) and `Na+TiO+VO' (BIC $= -104.49$) are statistically equivalent to it, while `Na only' (BIC $= -103.94$) also falls within the weak evidence regime. As expected, models including NH$_3$ and H$_2$O perform poorly (BIC $=$ $-101.38$ to $-95.40$), consistent with these species contributing negligibly in the visible. `VO only' (BIC $= -98.33$) shows strong evidence against it, suggesting VO alone is unlikely to account for the observed spectral features.
\par The slight preference for TiO-containing models is supported by the distinct absorption feature near $\sim$480~nm visible in the spectrum (Fig.~\ref{HD2 - Final}), consistent with TiO opacity \citep{Desert2008_TiO_VO_HD209458b}, whose absorption bands in the blue-green optical provide strong leverage for distinguishing it from other absorbers. The gradual increase in transit depth from $\sim$400~nm to $\sim$550~nm is consistent with models including Na absorption in the pressure-broadened line wings \citep{sing2008detailing}, though this signature is more subtle than the pronounced TiO feature. The close tie between `Na+TiO' and `TiO only' suggests that TiO-containing models are most strongly favoured in the visible, while models including Na and VO contributions, though plausible, cannot be statistically confirmed. Notably, `NH$_3$+H$_2$O+Na+TiO' approaches the threshold for very strong evidence against it (BIC $= -95.40$), demonstrating that adding infrared-sensitive species to an already well-performing model actively degrades the fit rather than improving it. These results are broadly consistent with \citet{Santos2020} and reinforce the robustness of CDT for atmospheric characterisation, while highlighting the value of model comparison frameworks in distinguishing between compositionally similar exoplanet atmospheres.

\subsection{HD~189733\,b: Transmission spectrum and systematic tests}\label{XXX}

\par We applied the CDT technique to HD~189733\,b for the first time. The residual CCF matrices show notable wavelength-dependent behaviour. Figure~\ref{HD1A} displays results for
three representative wavelength bins: the white light of the second night, a blue bin [36,47] and a red bin [158,163]. Each row shows the observed residual CCF matrix, the model with best-fit parameters, and the residuals. We observe a persistent chromatic trend in the out-of-transit residual CCFs, strongly present in blue wavelength bins but absent or faint in redder bins, consistent with a stable but wavelength-dependent stellar contamination signal rather than temporal variability within the baseline. Pre-transit, the trend appears as a streak of negative residuals in the centre of the CCF, which inverts to positive residuals post-transit. The largest amplitudes ($\sim$0.002--0.003) are found in the four bluest bins (378--457\,nm), particularly [36,47] and [48,59]. The trend fades gradually with increasing wavelength, remaining weakly discernible in some bins beyond $\sim$460\,nm (such as [80,83]) before becoming indistinguishable from noise.

\par We note that the residual pattern resembling the planetary signal likely reflects a combination of two effects. First, the SOAP forward model assumes a Gaussian line profile for each stellar surface element, which does not fully capture the true, non-Gaussian CCF shape or its asymmetries model. Second, residual noise or low-level contamination (e.g. from blended stellar lines or imperfect telluric masking) in this particular bin can produce an apparently coherent residual by chance, particularly at lower signal-to-noise.

\par
\begin{figure}[!htbp]
    \centering
    \includegraphics[width=0.85\columnwidth]{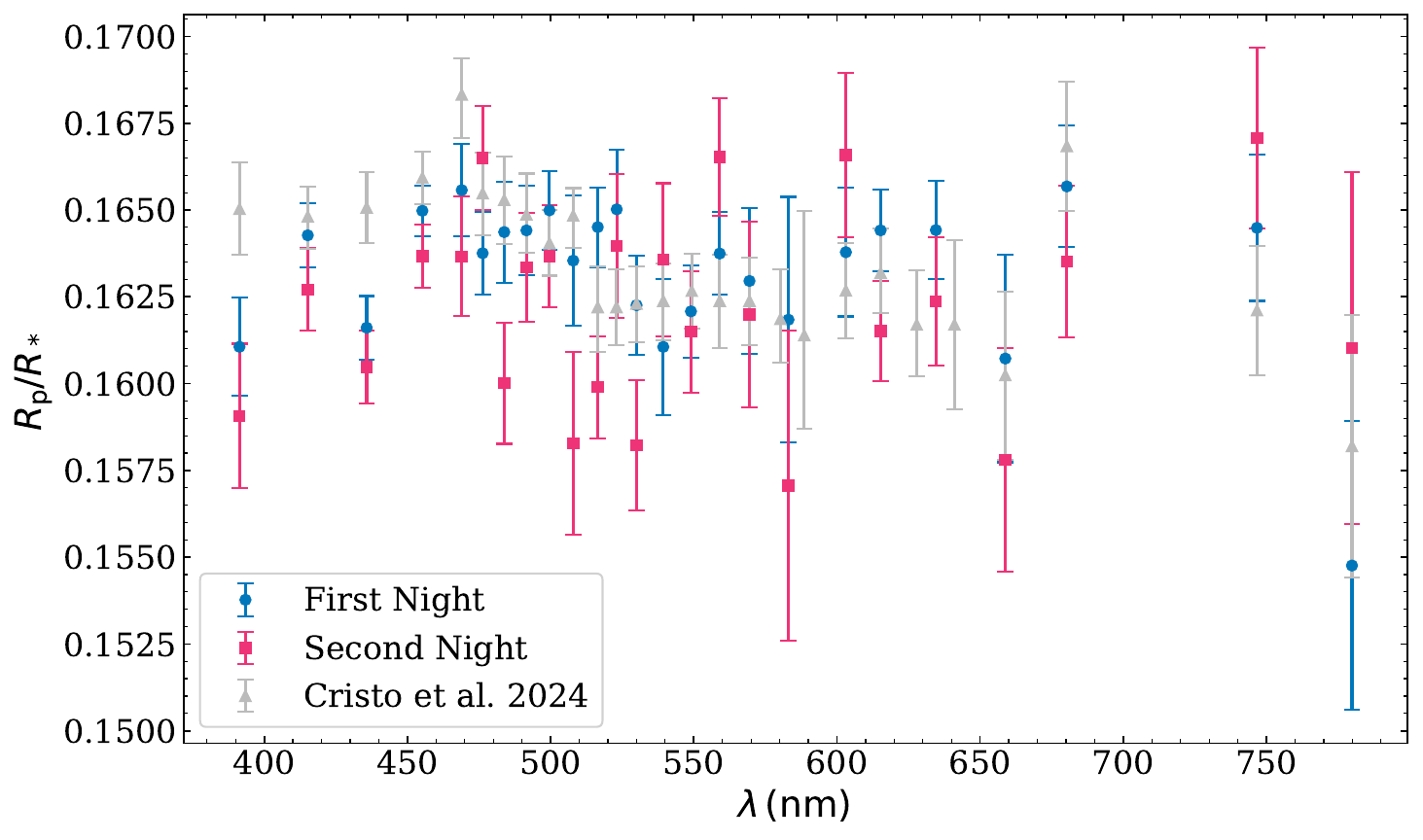}
    \includegraphics[width=0.85\columnwidth]{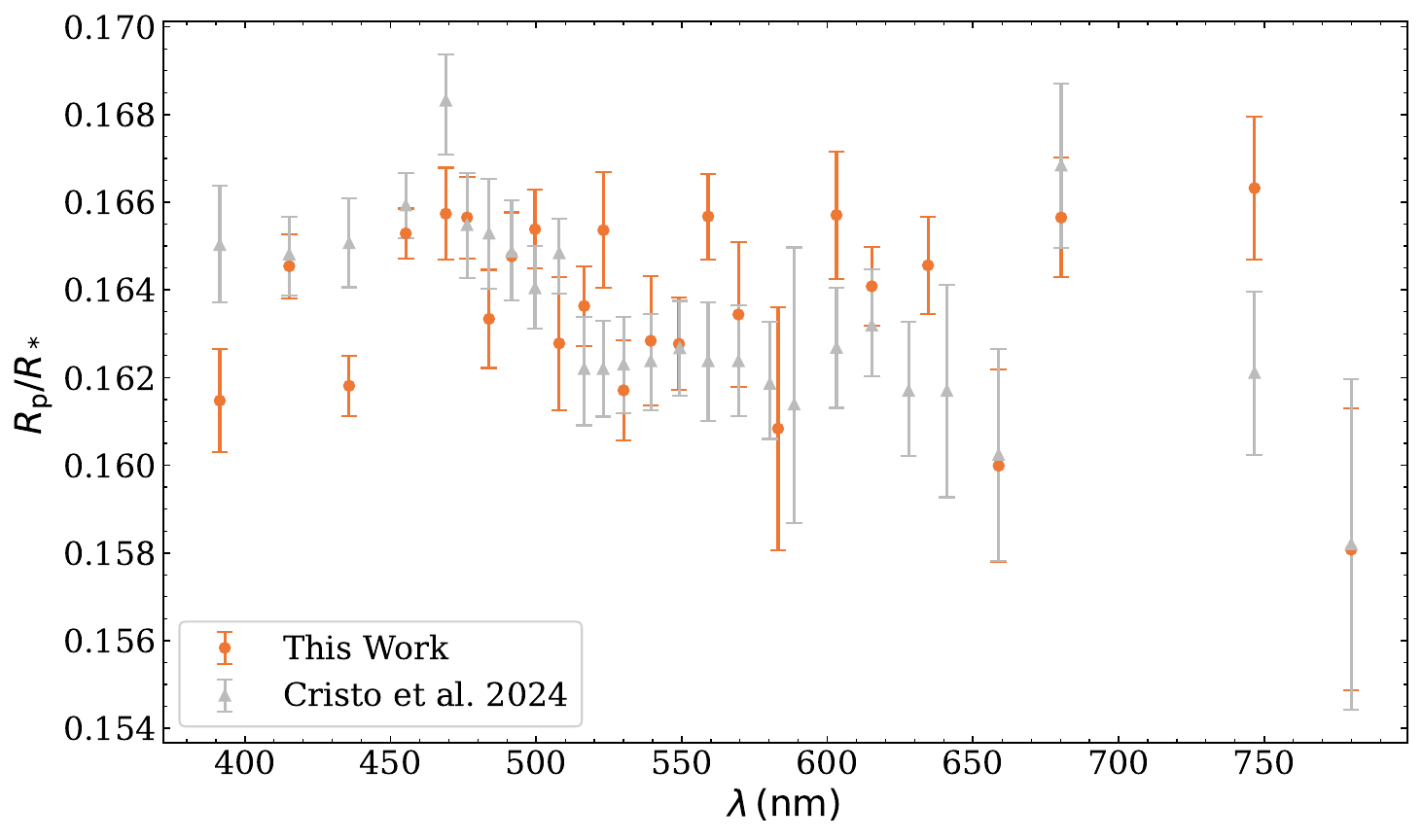}
    \caption{Transmission spectrum of HD~189733\,b (with telluric
    correction (DRS~3.3.0)) compared to that from \citet{Cristo2024} (grey triangles,
    CRM). Top: First night (blue circles, shift $+0.003$) and second night (pink squares, shift $+0.006$). Bottom: Combined retrieval of both nights (orange circles, shift $+0.005$).}
    \label{HD1 - Final}
\end{figure}

 Figure~\ref{HD1 - Final} compares the transmission spectrum, retrieved in this work using CDT, with that obtained by \citet{Cristo2024} via the CRM effect. Table~\ref{tab:HD1 Bins} presents the retrieved values of $R_p/R_\star$ for each wavelength bin. This nominal retrieval was performed on observations reduced with DRS version~3.3.0 (which includes telluric correction).

\par The top panel of Fig.~\ref{HD1 - Final} reveals substantial differences between the two observing nights. The second night exhibits greater dispersion, and several bins show marked deviations from the literature values. These discrepant regions overlap or lie near known
stellar absorption lines and atomic features. Unlike HD~209458\,b, the agreement between CDT results and the chromatic RM measurements of \citet{Cristo2024} are less consistent for this more active host star, with some points falling outside of $2\sigma$.

\par Chromatic Doppler tomography utilises the full information content of the CCF rather than a single RV measurement. Because CDT uses the full 2D structure of the residual CCF matrix rather than a single integrated RV value, stellar activity that manifests as a distortion in the residual map, such as an evolving active region during transit, may have a larger impact on CDT than on CRM, where such distortions are partially averaged out in the Gaussian fit to the CCF centroid. This difference in methodology could explain the deviations and night-to-night dispersion observed between our results and those reported in the literature, particularly for the magnetically active star HD~189733. Given the combination of unfavourable barycentric Earth radial velocity (BERV) alignment, enhanced telluric contamination at lower transit altitudes, potential stellar activity systematics, and the sensitivity of CDT to CCF distortions for this active host star, a PLATON atmospheric retrieval was not performed for HD~189733\,b, as the retrieved transmission spectrum cannot be confidently disentangled from these systematic contributions.

\subsubsection{Tests: DRS version and telluric effect}

\par To investigate the sources of disagreement, we performed a retrieval using a different data reduction pipeline. The retrieval employing DRS version 3.3.0, which includes dynamic telluric correction, is hereafter referred to as `nominal'.
\begin{figure}[!htbp]
    \centering
    \includegraphics[width=0.85\columnwidth]{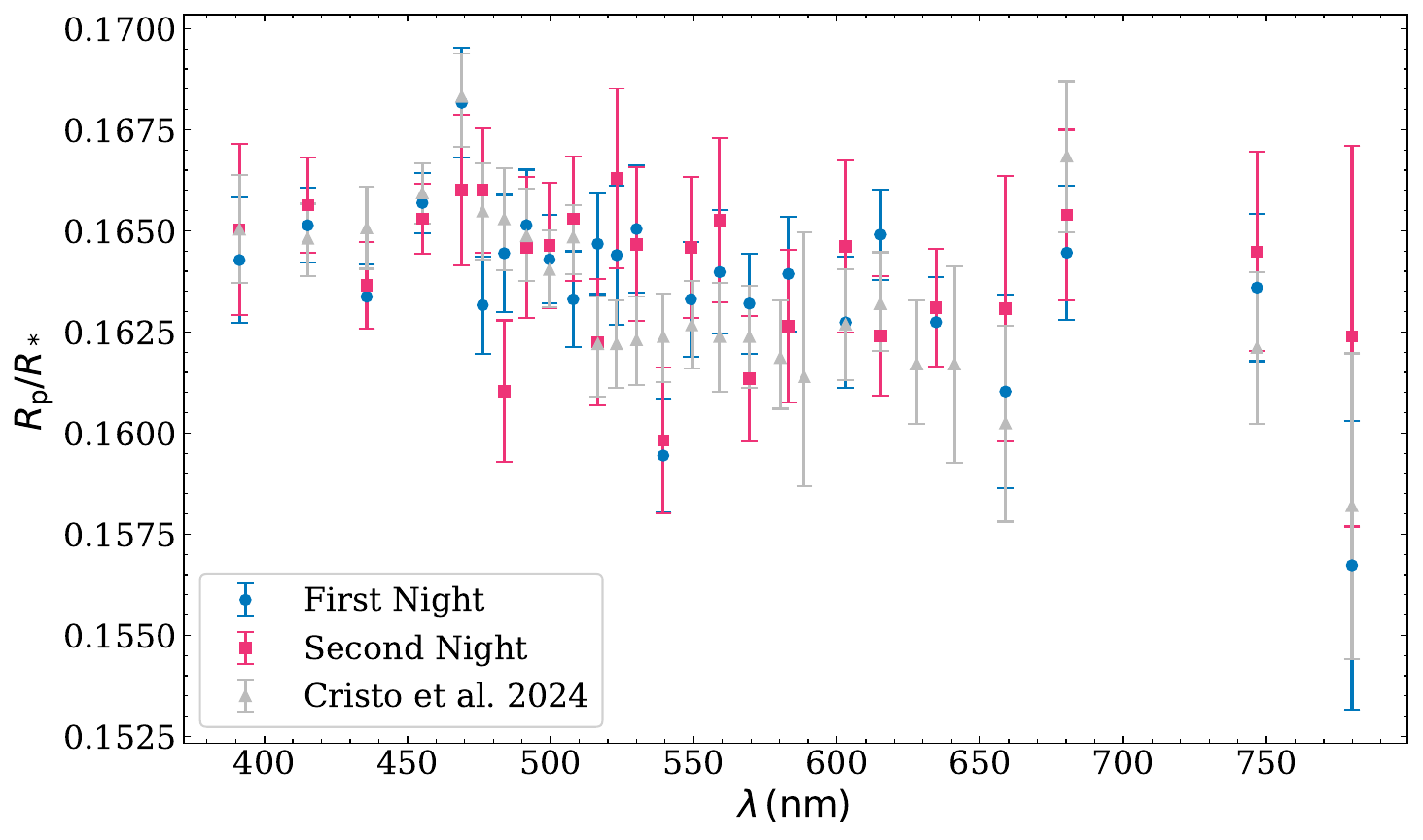}
    \includegraphics[width=0.85\columnwidth]{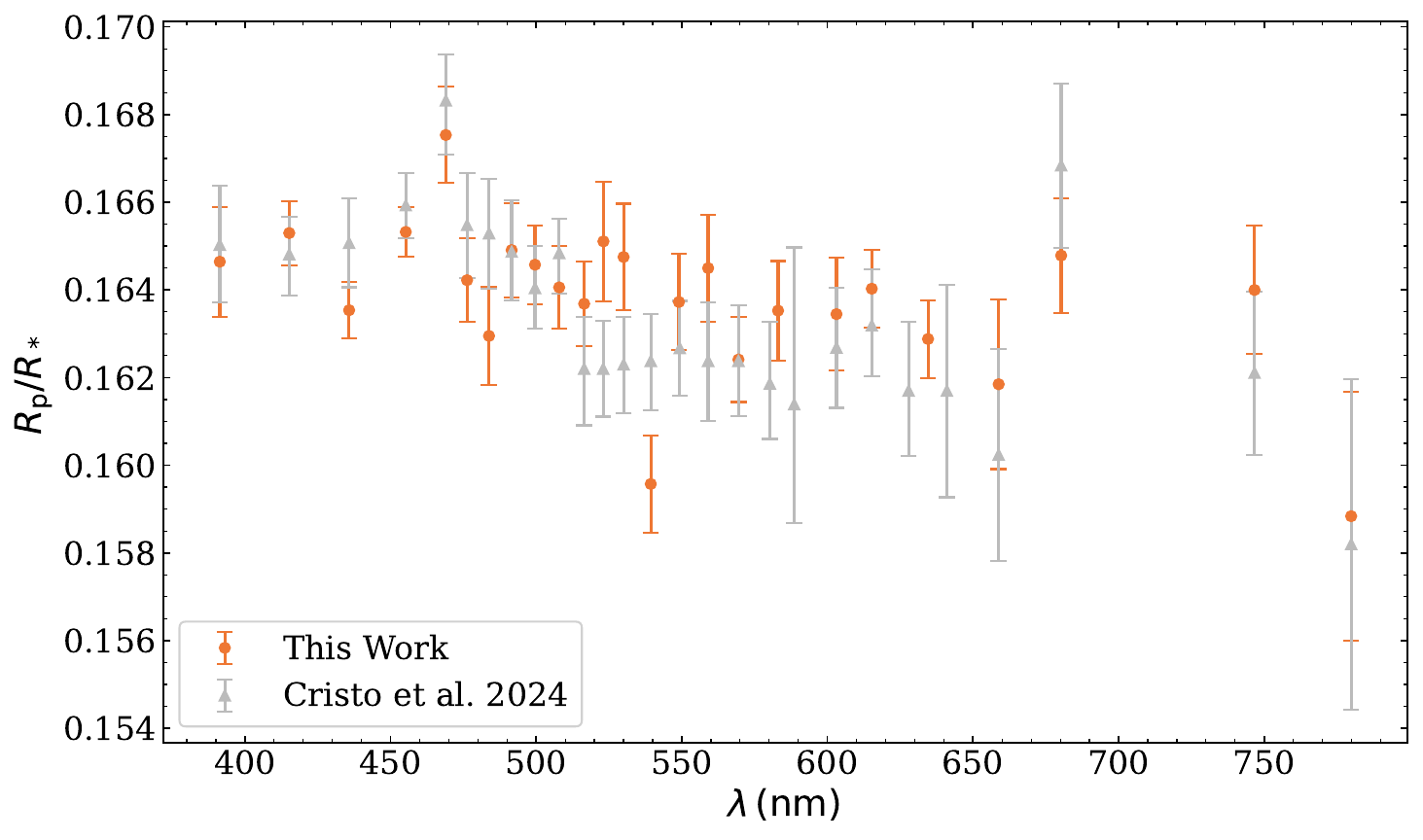}
    \caption{Transmission spectrum of HD~189733\,b without telluric correction (DRS 2.3.1) compared with \citet{Cristo2024} (grey triangles, CRM). Top: First night (blue circles, shift $+0.003$) and second night (pink squares, shift $+0.006$). Bottom: Combined retrieval of both nights (orange circles, shift $+0.004$).}
    \label{HD1 - Final Tel}
\end{figure}

\par The second test used observations reduced with DRS version 2.3.1, the same version employed by \citet{Cristo2024}, which does not include telluric correction. Figure~\ref{HD1 - Final Tel} shows the retrieval for this version of the DRS and that the two DRS versions yield non-overlapping spectra. Results from DRS 2.3.1 align more closely with \citet{Cristo2024}, suggesting that differences in telluric line treatment between DRS versions may impact the retrieved transmission spectrum. Nevertheless, since the masks used to construct the CCFs exclude telluric lines, telluric contamination should be partially mitigated regardless of DRS version.

\subsubsection{Rayleigh scattering analysis}

\par
\begin{figure}[!htbp]
    \centering
    \includegraphics[width=0.85\columnwidth]{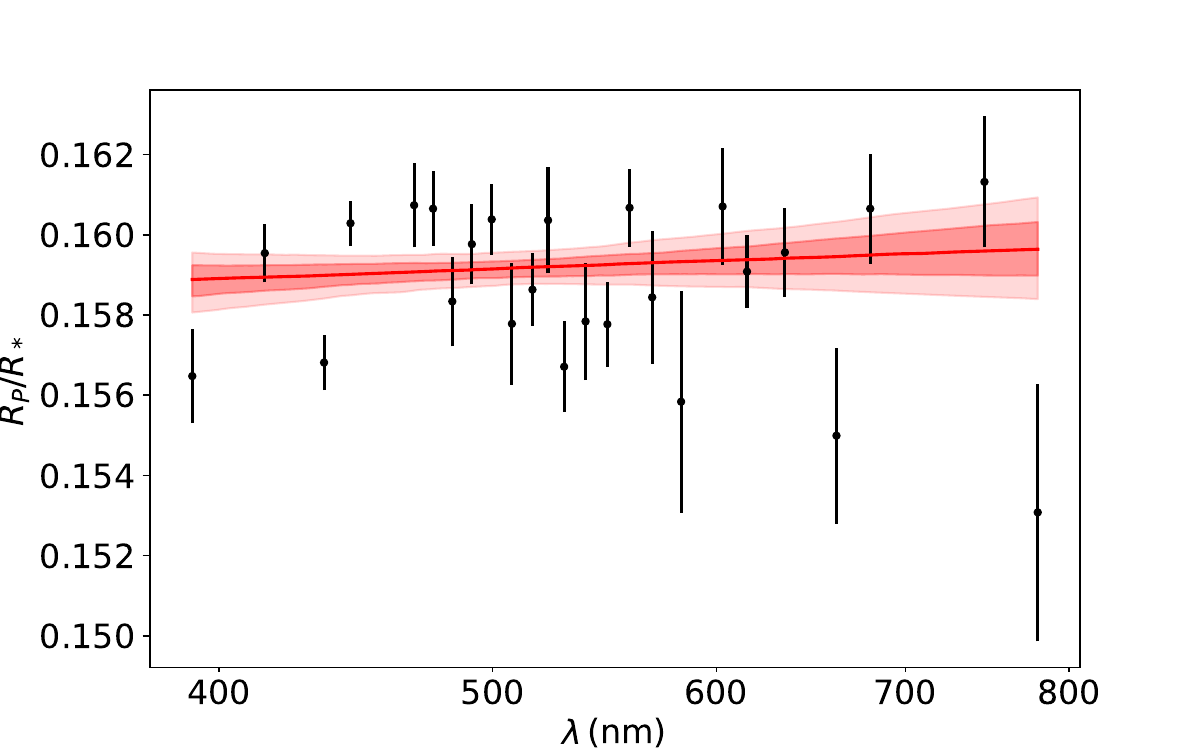}
    \includegraphics[width=0.85\columnwidth]{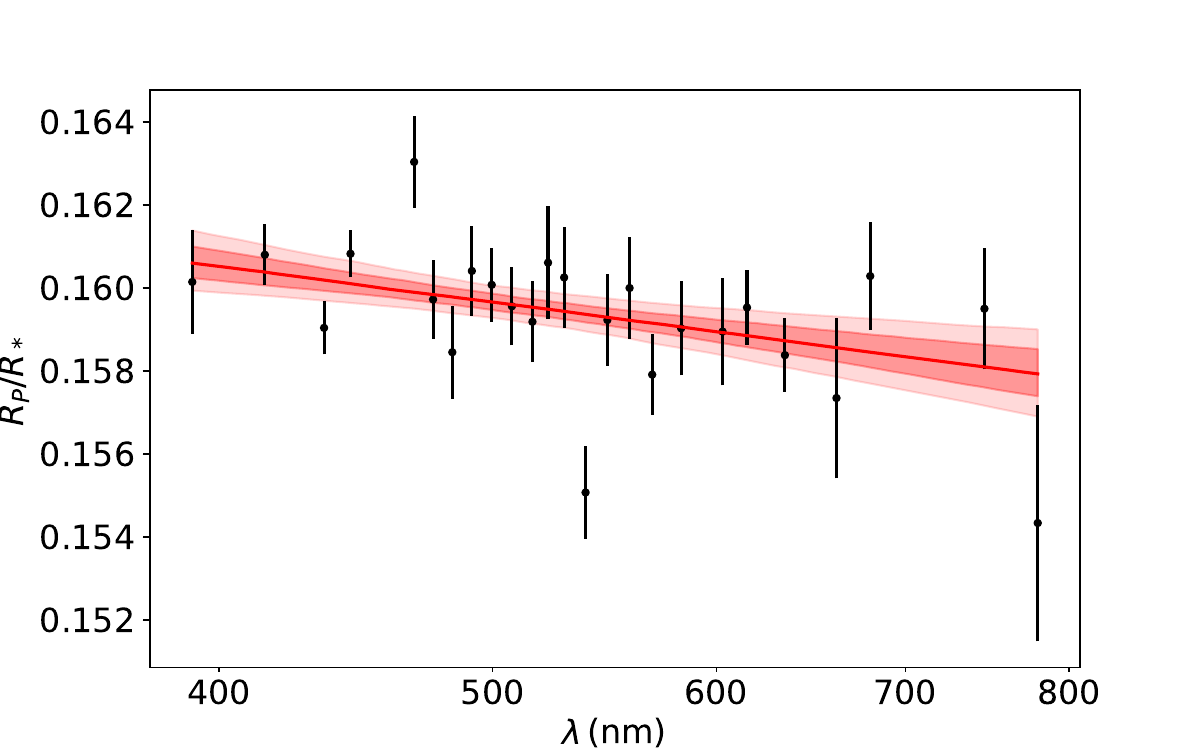}
    \caption{Linear fit (solid red line) to the transmission spectrum (dotted black) with 1$\sigma$ (dark-shaded) and 2$\sigma$ (light-shaded) confidence intervals for HD~189733\,b. Top: Nominal retrieval. Bottom: DRS 2.3.1 without telluric correction.}
    \label{Rayleigh Fits}
\end{figure}

 The wavelength dependence of the transmission spectrum provides diagnostic information about atmospheric scattering processes. We performed a linear fit to the log-wavelength dependence to detect Rayleigh scattering, which has been reported in previous studies of HD~189733\,b \citep{Cristo2024}. This analysis was applied to the combined retrieval spectra for two model configurations: nominal retrieval and DRS 2.3.1 without telluric correction, as shown in Fig.~\ref{Rayleigh Fits}. The fit parameters are listed in Table~\ref{TS Rayleigh Fit}, where $\alpha$ indicates the scattering slope (Rayleigh scattering corresponds to $\alpha \approx -4$, while $\alpha < -4$ indicates super-Rayleigh scattering), the intercept gives $R_p/R_{\star}$ at $\lambda = 0$, and the mean $R_p/R_\star$ is averaged across all wavelengths.

\par In the nominal retrieval, the slopes $\alpha$ are positive for all cases, with the second night ($\alpha = 5.40$) exhibiting a steeper slope than the first night ($\alpha = 1.35$), consistent with the visual impression that the second night's spectrum rises more towards longer wavelengths. However, both slopes are consistent with zero within uncertainties. The combined dataset yields an intermediate slope of $\alpha = 3.00 \pm 3.96$, also consistent with a flat spectrum.

\par For the case without telluric correction (DRS 2.3.1), the slopes become consistently negative across all nights ($\alpha \approx -11.0$ to $-11.6$), indicating a super-Rayleigh-like decline towards longer wavelengths. The intercept values are correspondingly higher due to the negative slope. These results align more closely with the steep negative slope reported by \citet{Cristo2024} ($\alpha = -31 \pm 5$), who also used DRS 2.3.1.

\section{Discussion}\label{Sec.5}

\subsection{Atmospheric composition of HD~209458\,b}

\par Previous atmospheric retrievals have investigated the composition of HD~209458\,b's atmosphere using ESPRESSO data with differing conclusions. \citeauthor{EsparzaBorges2022}~(\citeyear{EsparzaBorges2022}) employed a CDT approach. Using PLATON, they modelled a hydrogen-helium dominated atmosphere with solar abundances. Their results favoured models including NH$_3$ or NH$_3$ + H$_2$O over simpler H/H$_2$/He compositions, with pure stellar contamination ruled out. However, its inclusion in their retrievals make it difficult to distinguish between models with Na, K, or H$_2$O, and models including TiO and VO are strongly disfavoured in their analysis. The preference for NH$_3$-containing models is supported by independent studies in the infrared. \citet{MacDonald2017} reported possible NH$_3$ detection using HST/WFC3\footnote{Hubble Space Telescope / Wide Field Camera 3.}, while \citet{Giacobbe2021} robustly detected NH$_3$ (along with H$_2$O, CO, HCN, CH$_4$, and C$_2$H$_2$) in infrared GIANO-B data.

\par Interestingly, using CRM, \citet{Santos2020} find models including Na and/or TiO are favoured, with the broadband approach capturing variations on scales comparable to Na line wings. \citet{Casasayas2021} using HR transmission spectroscopy focused on line cores and did not detect absorption in ESPRESSO observations, likely due to overlap between the Doppler shadow and atmospheric features. The increased radius above $\sim 450$~nm in our data is consistent with models including Na absorption \citep{sing2008detailing,Desert2008_TiO_VO_HD209458b}. The $\sim 480$~nm bump could indicate that models including TiO are preferred \citep{Santos2020}, which has been proposed as a driver of thermal inversions \citep{Desert2008_TiO_VO_HD209458b,Parmentier2013_3D_mixing_HD209458b}, though significant thermal inversion has not been conclusively detected in HD~209458\,b \citep{Schwarz2015}.

\par Our retrieval results, summarised in Table~\ref{tab:model_comparison}, are consistent with \citet{Santos2020}, with the `Na+TiO' model preferred (BIC $= -105.38$) while models including NH$_3$ and H$_2$O perform poorly, thereby reinforcing the reliability of CDT and validating our implementation. A notable deviation appears in the bin just redwards of $500$~nm, present exclusively in the second night, which could indicate residual systematics, stellar variability, or a wavelength-dependent extraction effect.

\subsection{Stellar activity and observational systematics in HD~189733\,b}

\par \citet{Cristo2024} report a broadband transmission spectrum for HD~189733\,b from ESPRESSO data, which show a steep super-Rayleigh slope ($\alpha = -31 \pm 5$ in units of $H = 190$~km). Such steep negative slopes are rare and may indicate additional scattering mechanisms, stellar contamination, or systematic biases in the data reduction. Stellar activity and mask choice can introduce systematic biases in slope measurements \citep{Oshagh2020}. Because \citet{Cristo2024} used ESPRESSO's default stellar masks, it remains unclear how much of the observed slope originates from stellar contamination versus genuine atmospheric scattering. Notably, \citet{Oshagh2020} show that custom masks tailored to the observed stellar spectrum can significantly reduce such systematics compared to default binary masks, suggesting that the slope reported by \citet{Cristo2024} may be partly mask-dependent. Their PLATON atmospheric modelling favoured a Rayleigh-like scattering model over a flat spectrum, but including additional absorbing species reduces the slope to $\alpha \approx -22 \pm 7$, suggesting that compositional effects may partially account for the trend.

\par The fact that the retrieval using DRS 2.3.1 in this work (the same version as \citealt{Cristo2024}) produces results closer to their published spectrum suggests that DRS version differences significantly affect the retrieved transmission spectrum. This is unexpected, as telluric contamination should be partially mitigated by the exclusion of telluric lines from the CCF masks.

\par It might, however, be the result of an additional source of systematic contamination specific to HD~189733\,b. The BERV on both nights of observation was $+0.53$ and $-3.62$~km\,s$^{-1}$ respectively, both of which are very close to the systemic velocity of HD~189733 ($v_\mathrm{sys} \approx -2.3$~km\,s$^{-1}$), with separations of only $\sim$2.8 and $\sim$1.3~km\,s$^{-1}$. These separations correspond to wavelength offsets of $\sim$54 and $\sim$25~m\AA\ at 580~nm, comparable to or smaller than ESPRESSO's resolution element ($\Delta\lambda \approx 41$~m\AA\ at 580~nm, for $R = 140\,000$) and well within the CCF core ($\sigma_\mathrm{CCF} \approx 3$~km\,s$^{-1}$, derived from the white-light FWHM of $\sim$7~km\,s$^{-1}$). This near-coincidence means that stellar and telluric lines were effectively blended and could not be disentangled regardless of the reduction strategy employed, making telluric contamination extremely difficult to avoid. By contrast, for HD~209458\,b the BERV values of $+7.88$ and $-3.48$~km\,s$^{-1}$ correspond to separations of $\sim$22.6 and $\sim$11.2~km\,s$^{-1}$ from its systemic velocity ($v_\mathrm{sys} \approx -14.7$~km\,s$^{-1}$), placing the stellar lines well away from telluric features.

\par Compounding this, HD~189733 transits at a significantly lower altitude above the horizon than HD~209458 as seen from the observatory, resulting in a higher air mass and therefore stronger telluric absorption. The combination of unfavourable BERV alignment and lower transit altitude makes HD~189733\,b inherently more susceptible to telluric contamination than HD~209458\,b. This is further supported by the fact that our HD~209458\,b transmission spectrum, retrieved with the same CDT technique and without any telluric correction, shows good agreement with HST space-based observations. This agreement strongly suggests that telluric systematics are not a dominant source of error for HD~209458\,b, and that the larger discrepancies seen for HD~189733\,b are not necessarily driven by a fundamental limitation of the CDT method itself. Given the complexity of disentangling stellar activity, telluric contamination, and DRS systematics in the HD~189733\,b transmission spectrum, a PLATON atmospheric retrieval was not performed for this target.

\par An additional explanation for the discrepancy in the bluer wavelengths for the results of both techniques may lie in the intrinsic differences between CDT and CRM techniques. For example, CDT uses the full CCF shape, which may exhibit enhanced sensitivity to stellar spectral features compared to CRM's reliance on integrated RV shifts.
\par Previous studies have demonstrated that stellar activity can systematically alter transmission spectra \citep{Oshagh2013, Oshagh2013b}. Unocculted stellar spots reduce the total stellar flux. During transit, the planet preferentially blocks brighter (unspotted) regions, causing the planet to appear artificially larger at bluer wavelengths and mimicking Rayleigh scattering or molecular absorption features. Conversely, occulted spots produce localised bumps in the light curve and can obscure genuine atmospheric signals. Faculae and plages are expected to produce the opposite effect \citep{Oshagh2013b}.

\par \citet{Cristo2024} noted that the amplitude of the RM effect for the second night may indicate variations in the out-of-transit stellar signal, such as the presence of an active region or spot. \citet{Oshagh2020} report that such phenomena affect the RM signal and consequently bias chromatic analyses. We observe a persistent chromatic trend in the out-of-transit residual CCFs (Sect.~\ref{XXX}), present in blue wavelength bins but absent or faint in redder bins, consistent with a stable but wavelength-dependent stellar contamination signal rather than temporal variability within the baseline. If CDT exhibits greater sensitivity to stellar activity than CRM, a possibility that has not yet been thoroughly explored, this could explain the deviations in our retrieved transmission spectra compared to literature values.

\subsection{Methodological comparison: CDT versus CRM}

\par The differences observed between CDT and CRM results, particularly for HD~189733\,b, raise important questions about the relative sensitivities of these techniques to stellar contamination. Chromatic Doppler tomography exploits the full 2D structure of the residual CCF matrix, preserving information about line profile distortions across velocity space and time. In contrast, CRM reduces this information to a 1D RV time series by fitting Gaussians to the CCF and extracting centroids.

\par This difference in information content may explain why CDT shows enhanced sensitivity to wavelength-dependent stellar features. When stellar activity introduces asymmetries or localised flux variations across the stellar disk, these effects manifest as complex distortions in the CCF that may be averaged out or smoothed when reducing to a single RV measurement. The full CCF, however, retains this structure, potentially making CDT more sensitive to both genuine atmospheric signals and stellar contamination.

\par For relatively quiet stars such as HD~209458, this enhanced sensitivity appears to provide cleaner atmospheric retrievals with good agreement across multiple studies. For active stars such as HD~189733, however, the increased sensitivity to stellar features may require more sophisticated modelling of stellar contamination, potentially including explicit treatment of active regions, faculae, and spot evolution.

\section{Conclusions}\label{Sec.6}

\par In this work we showcased a new update of the CaRM code and its application to two benchmark planets: HD~189733\,b and HD~209458\,b. Chromatic Rossiter--McLaughlin was updated to include the CDT for retrieving broadband transmission spectra from high-resolution spectroscopy, extending the methodology of \citet{EsparzaBorges2022} for systematic application to ESPRESSO and similar datasets.

\par Through systematic tests on artificial data, we demonstrated that simultaneous fitting of the master-out CCF and residual CCF matrix significantly improves parameter precision compared to fitting the residual matrix alone. We identified and resolved a bimodal distribution artefact through careful CCF normalisation using asymmetrically defined wings and appropriate error estimation and confirmed robustness to realistic observational noise levels through white noise sensitivity tests.

\par For HD~209458\,b, we retrieved a transmission spectrum spanning 380--790~nm in good agreement with previous studies, including \citet{Santos2020}. Atmospheric retrieval using PLATON slightly favours models including TiO, with Na+TiO achieving the lowest BIC ($-105.38$) and TiO-only closely following (BIC $= -104.57$), suggesting that TiO is the most likely dominant opacity source in the visible range. The characteristic absorption feature near $\sim$480~nm is consistent with the TiO-containing models, whereas the gradual increase towards bluer wavelengths is consistent with models including pressure-broadened Na absorption. The VO-only model (BIC $= -98.33$) shows strong evidence against it, suggesting VO alone is unlikely to account for the observed spectral features.

\par For HD~189733\,b, we observe systematic differences between CDT and CRM results that correlate with stellar activity signatures visible in blue wavelength bins. Our Rayleigh scattering slope measurements reveal a strong dependence on the data reduction pipeline, ranging from $\alpha \approx +3$ with the nominal DRS~3.3.0 reduction to $\alpha \approx -11$ with DRS~2.3.1, thereby highlighting the importance of telluric correction and stellar activity mitigation. We further identify the near-coincidence of the BERV with the systemic velocity of HD~189733 (separations of only $\sim$1.3--2.8~km\,s$^{-1}$, compared to 11--23~km\,s$^{-1}$ for HD~209458\,b) as a contributing factor, effectively blending stellar and telluric lines and naturally explaining the cleaner transmission spectrum recovered for the latter target.

\par The differences between CDT and CRM results, particularly for the active star HD~189733, suggest that CDT may exhibit greater sensitivity to stellar spectral features than CRM due to its exploitation of the full 2D CCF structure rather than integrated RV measurements. For quiet stars, this enhanced sensitivity appears to improve atmospheric signal detection; for active stars, it requires careful modelling of stellar contamination, potentially including an explicit treatment of active regions, spots, and faculae.

\par Several important avenues remain for future work. A quantitative comparison of CDT and CRM sensitivities to stellar contamination through forward modelling would help disentangle astrophysical and instrumental contributions to the retrieved spectra. The development of explicit stellar activity models within the CDT framework and the application of the method to larger samples of targets spanning a range of stellar activity levels, would establish empirical relationships between activity and CDT/CRM agreement.
\par This work further establishes CDT as a robust and complementary technique to traditional transmission spectroscopy methods. The implementation within CaRM provides an accessible, validated pipeline for the community. Understanding systematic effects related to stellar activity will be essential for leveraging CDT's enhanced sensitivity to retrieve accurate atmospheric properties for planets orbiting active stars, ultimately enabling robust atmospheric characterisation across diverse exoplanet populations.

\begin{acknowledgements}
    This work was supported by Fundação para a Ciência e a Tecnologia (FCT) through national funds under the research grant UID/04434/2025 (DOI 10.54499/UID/04434/2025). This work was funded by the European Union (ERC, FIERCE, 101052347). Views and opinions expressed are however those of the author(s) only and do not necessarily reflect those of the European Union or the European Research Council. Neither the European Union nor the granting authority can be held responsible for them.
    HMC acknowledges support from the UKRI Future Leaders Fellowship grant (MR/S035214/1, MR/Y011759/1). O.D.S.D. acknowledges support from e-CHEOPS (PEA No 4000142255).
\end{acknowledgements}

\bibliographystyle{aa}
\bibliography{Bibliography}

\begin{appendix}
\onecolumn

\section{Parameter values, tests, and $R_p/R_\star$}\label{TSB}

\begin{table}[h!]
\centering
\caption{Final reference values used for the retrievals with the SOAP model for HD~209458\,b.}
\small
\begin{tabular}{ccc}
\hline
\hline
Parameter & Value & Source \\
\hline
$R_{\star} (R_\odot)$     & $1.203$    & \citeauthor{Santos2020}~\citeyear{Santos2020} \\
$T_{eff} (K)$       & $6118 \pm 25$   & \citeauthor{Sousa8}~\citeyear{Sousa8} \\
log($g$)            & $4.36 \pm 0.04$   & \citeauthor{Sousa8}~\citeyear{Sousa8} \\
$[Fe/H](dex)$       & $0.03 \pm 0.02$   & \citeauthor{Sousa8}~\citeyear{Sousa8} \\
$T_0$ (MBJD)        & $24552.16405640 \pm 0.38 \times 10^{-6}$   & \citeauthor{Santos2020}~\citeyear{Santos2020} \\
$P$(days)           & $3.52474859_{-0.000036}^{+0.000076}$ & \citeauthor{Zellem14}~\citeyear{Zellem14} \\
$a(R_{\star})$            & $8.48509$   & \citeauthor{Southworth2010}~\citeyear{Southworth2010} \\
$\lambda(^\circ)$    & $0.6$   & \citeauthor{Santos2020}~\citeyear{Santos2020} \\
$P_{rot}$(days)     & $15.7$   & \citeauthor{Mazeh2000}~\citeyear{Mazeh2000} \\
$R_p(R_{\star})$          & $0.1201$   & \citeauthor{Southworth2010}~\citeyear{Southworth2010} \\
$i_*(^\circ)$        & $90$  & \citeauthor{Cristo2024}~\citeyear{Cristo2024} \\
$i_p(^\circ)$        & $86.59$   & \citeauthor{Triaud9}~\citeyear{Triaud9} \\
\hline
\end{tabular}
\tablefoot{Values from \citet{Sousa8} were taken from the SWEET-Cat catalogue.}
\label{tab:HD2 Parameters}
\end{table}

\begin{table}[h!]
\centering
\caption{Final reference values used for the retrievals with the SOAP model for HD~189733\,b.}
\small
\begin{tabular}{ccc}
\hline
\hline
Parameter & Value & Source \\
\hline
$R_{\star} (R_\odot)$     & $0.766_{-0.013}^{+0.007}$    & \citeauthor{Triaud9}~\citeyear{Triaud9}   \\
$T_{eff} (K)$       & $4969 \pm 43$   & \citeauthor{Sousa18}~\citeyear{Sousa18}   \\
log($g$)            & $4.60 \pm 0.01$   & \citeauthor{Sousa18}~\citeyear{Sousa18}   \\
$[Fe/H](dex)$       & $-0.07 \pm 0.02$   & \citeauthor{Sousa18}~\citeyear{Sousa18}   \\
$T_0$ (MBJD)        & $53988.30339_{-0.000039}^{+0.000072}$   & \citeauthor{Triaud9}~\citeyear{Triaud9}   \\
 P(days)            & $ 2.21857312_{-0.000036}^{+0.000076}$ & \citeauthor{Triaud9}~\citeyear{Triaud9}   \\
 $a$($R_{\star}$)         & $8.7686_{-0.0081}^{+0.0082}$   & \citeauthor{Cristo2024}~\citeyear{Cristo2024}   \\
 $\lambda(^\circ)$       & $-1.00_{-0.23}^{+0.020}$   & \citeauthor{Cristo2024}~\citeyear{Cristo2024}   \\
 $P_{rot}$(days)    & $11.454_{-0.088}^{+0.0092}$   & \citeauthor{Cristo2024}~\citeyear{Cristo2024}   \\
  $R_p(R_{\star}$)        & $0.1602_{-0.0035}^{+0.0039}$   & \citeauthor{Triaud9}~\citeyear{Triaud9}   \\
  $i_*(^\circ)$          & $71.87_{-6.91}^{+5.55}$  & \citeauthor{Cristo2024}~\citeyear{Cristo2024}\\
  $i_p(^\circ)$          & $85.465_{-0.021}^{+0.020}$   & \citeauthor{Cristo2024}~\citeyear{Cristo2024}   \\
\hline
\end{tabular}
\tablefoot{These are the same values used in \citet{Cristo2024}.}
\label{tab:HD1 Parameters}
\end{table}

\begin{figure*}[h!]
    \includegraphics[width=0.5\textwidth]{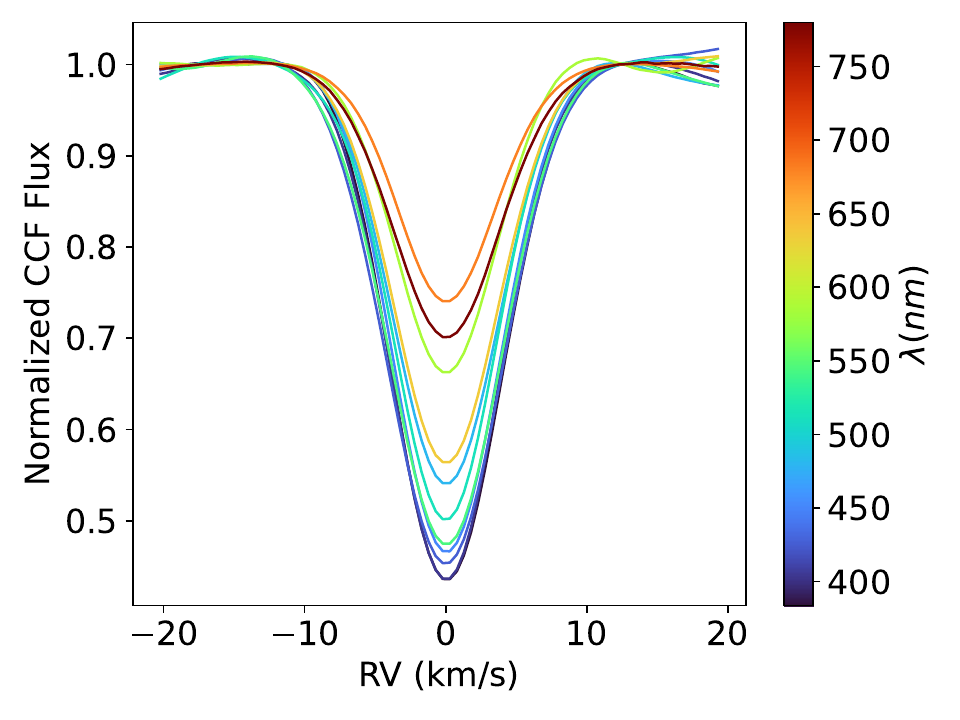}
    \includegraphics[width=0.5\textwidth]{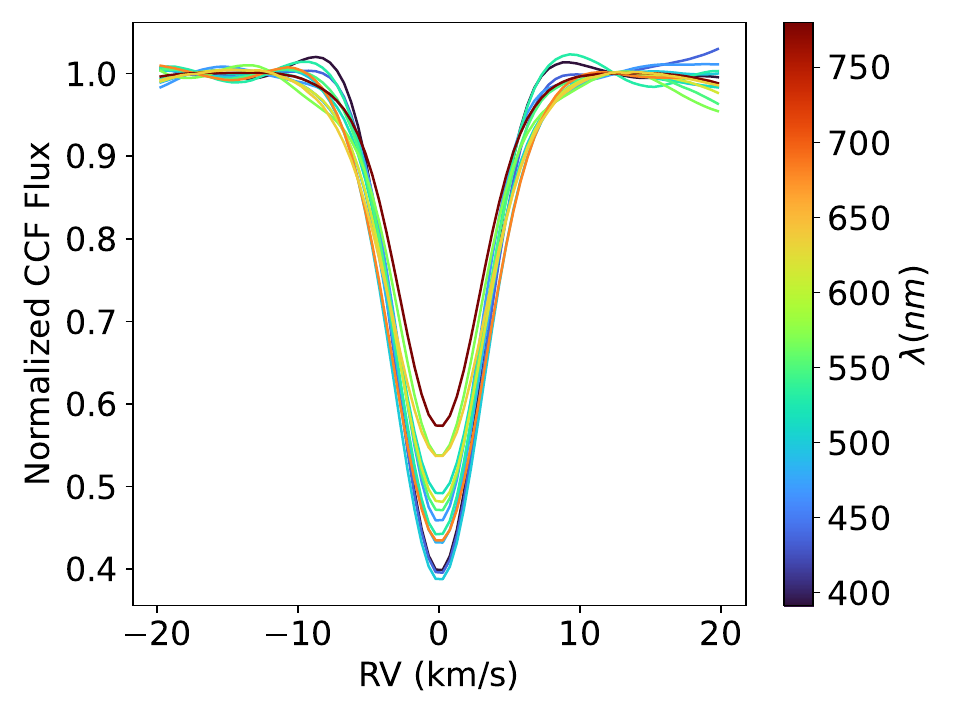}
    \caption{Master-out examples for the central wavelength of every-other defined bin (in nm) (see Appendix~\ref{TSB}) for the second night of observations of HD~209458\,b (left) and the first night of observations for HD~189733\,b (right).}
    \label{MO EX 2}
\end{figure*}

\clearpage
\begin{figure*}[h!]
    \centering
    \includegraphics[width=0.49\textwidth]{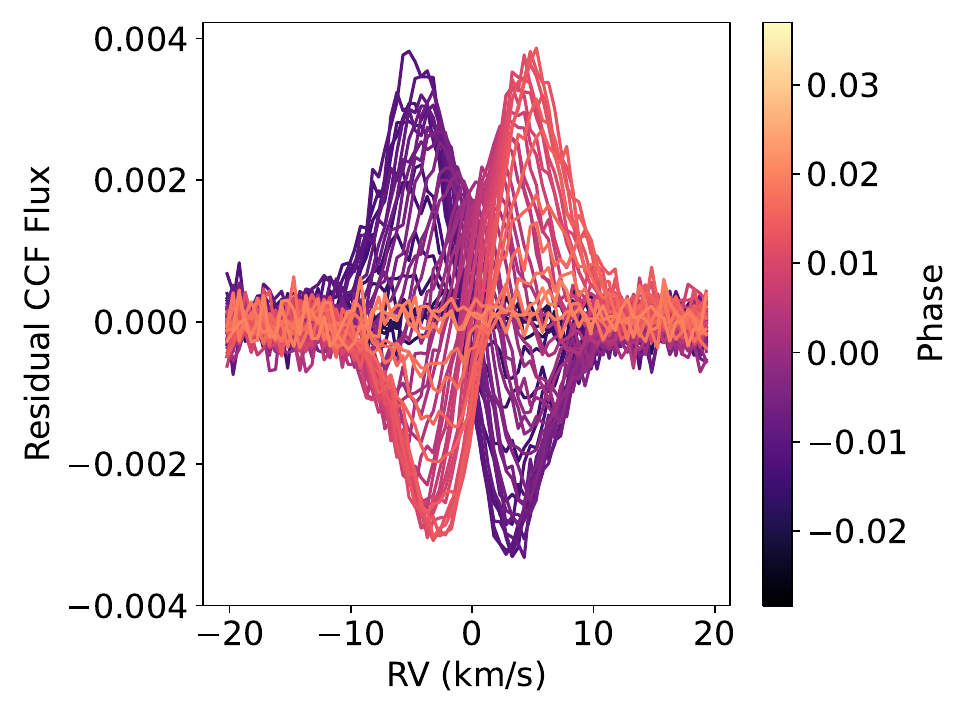}
    \includegraphics[width=0.49\textwidth]{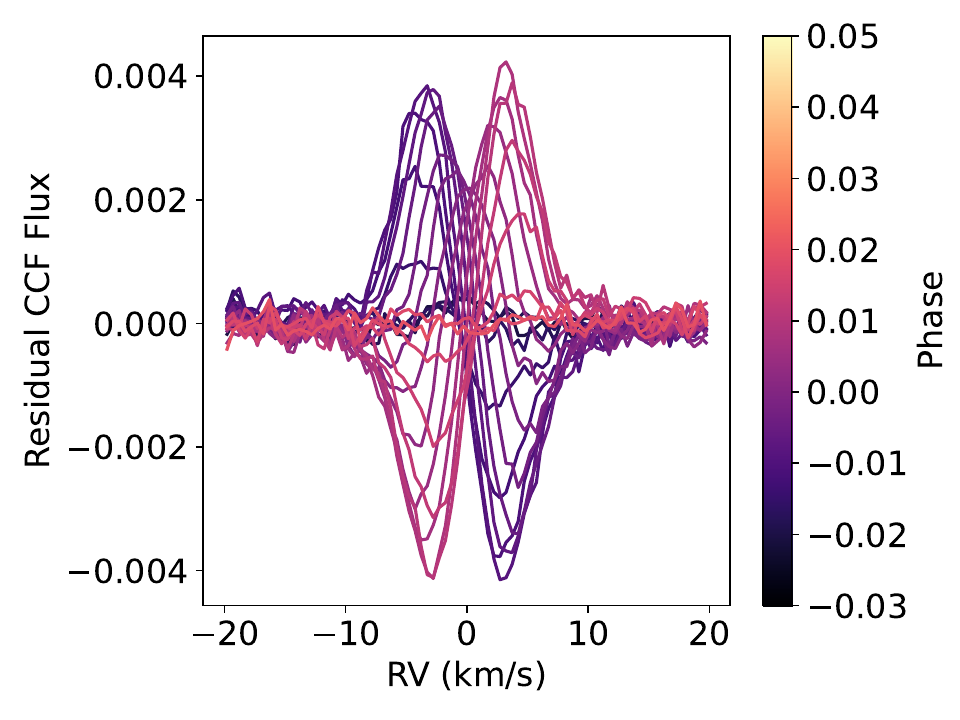}
    \includegraphics[width=0.49\textwidth]{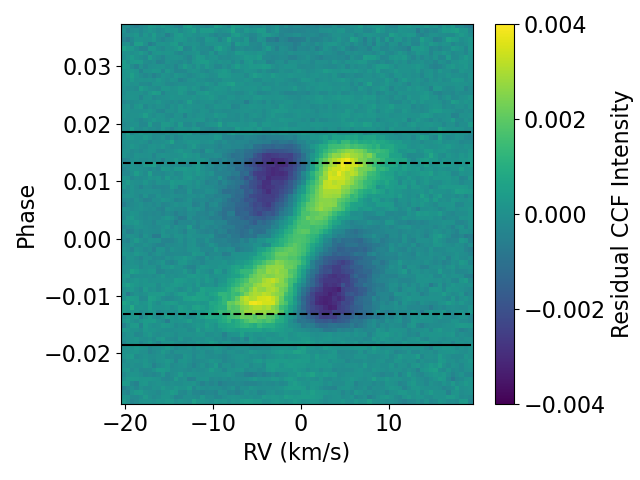}
    \includegraphics[width=0.49\textwidth]{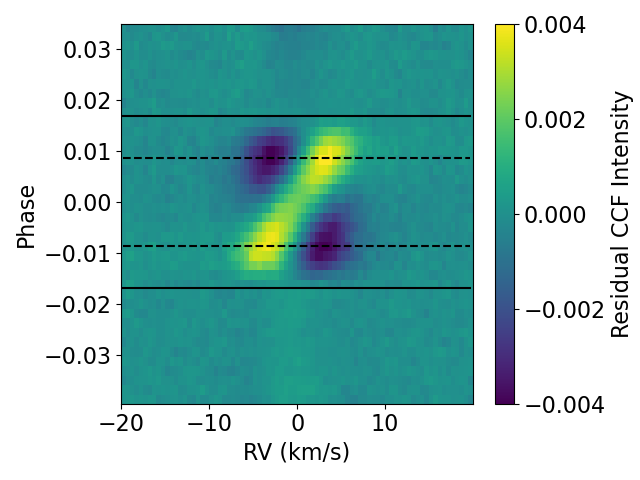}
     \caption{Residual CCFs (top) and residual CCF matrix (bottom) in white light for HD~209458\,b (second night, left) and HD~189733\,b (first night, right). The solid black lines correspond to the beginning and end of transit, and the dashed lines correspond to the end of ingress and beginning of egress.}
    \label{RMC both WL 2}
\end{figure*}

\begin{table*}[h!]
\centering
\caption{Fitted values and percentage errors for artificial data using only the residual CCF matrix and simultaneously using both the residual CCF matrix and master-out.}
\begin{tabular}{lcccccc}
\hline
\hline
 & \multicolumn{3}{c}{RCM only} & \multicolumn{3}{c}{RCM + MO} \\
Parameter & Input value & Fitted value & Error (\%) & Input value & Fitted value & Error (\%) \\
\hline
\multicolumn{7}{c}{$R_{\mathrm{p}}/R_{\star} = 0.155$} \\
\hline
$R_{\mathrm{p}}/R_{\star}$  & 0.155  & 0.1543  & 0.45  & 0.155  & 0.1550  & 0.022 \\
Depth                       & 0.6907 & 0.6968  & 0.88  & 0.6907 & 0.6907  & 0.0002 \\
FWHM (km\,s$^{-1}$)        & 7.131  & 7.1305  & 0.008 & 7.131  & 7.1310  & 0.0003 \\
\hline
\multicolumn{7}{c}{$R_{\mathrm{p}}/R_{\star} = 0.157$} \\
\hline
$R_{\mathrm{p}}/R_{\star}$  & 0.157  & 0.1571  & 0.039 & 0.157  & 0.1570  & 0.029 \\
Depth                       & 0.6907 & 0.6904  & 0.049 & 0.6907 & 0.6907  & 0.0001 \\
FWHM (km\,s$^{-1}$)        & 7.131  & 7.1221  & 0.13  & 7.131  & 7.1310  & 0.0006 \\
\hline
\multicolumn{7}{c}{$R_{\mathrm{p}}/R_{\star} = 0.1602$} \\
\hline
$R_{\mathrm{p}}/R_{\star}$  & 0.1602 & 0.1602  & 0.001 & 0.1602 & 0.1602  & 0.001 \\
Depth                       & 0.6907 & 0.6910  & 0.005 & 0.6907 & 0.6907  & 0.0001 \\
FWHM (km\,s$^{-1}$)        & 7.131  & 7.1313  & 0.004 & 7.131  & 7.1313  & 0.0006 \\
\hline
\end{tabular}
\label{tab:validation}
\end{table*}
\clearpage

\begin{figure*}[h!]
    \centering
    \includegraphics[width=0.49\textwidth]{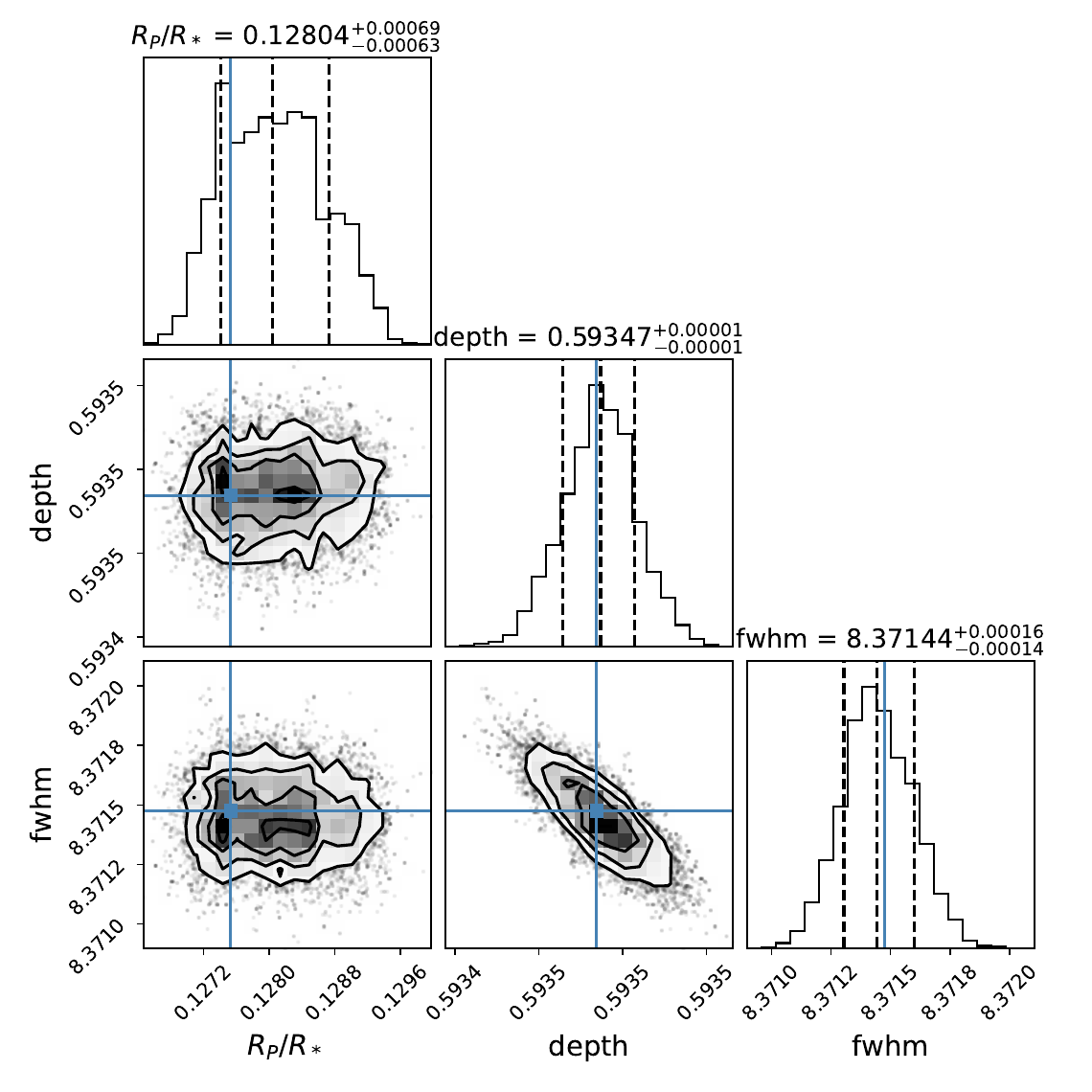}
    \includegraphics[width=0.49\textwidth]{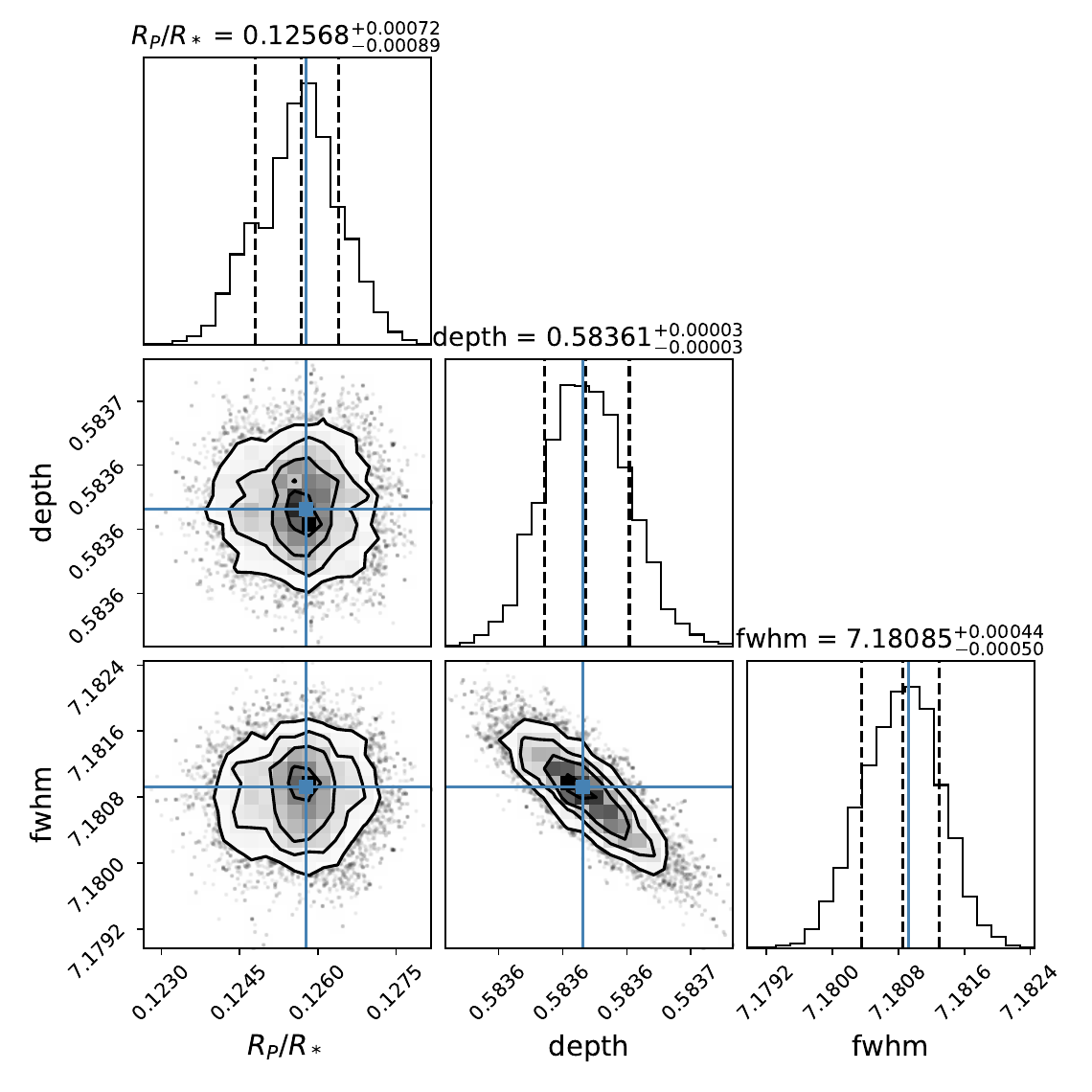}
    \includegraphics[width=0.49\textwidth]{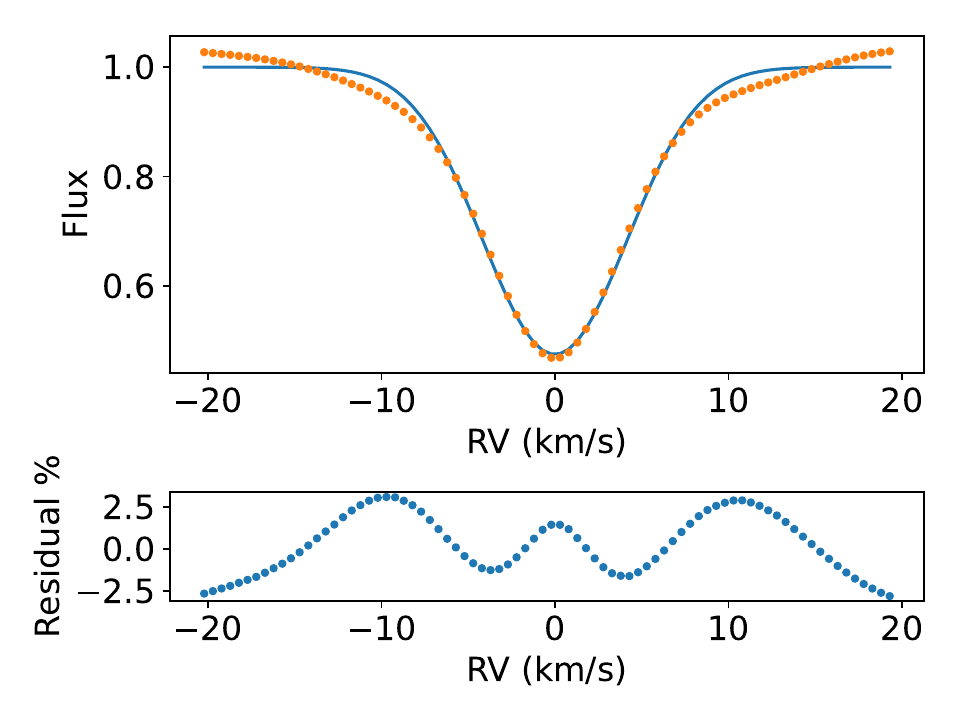}
    \includegraphics[width=0.49\textwidth]{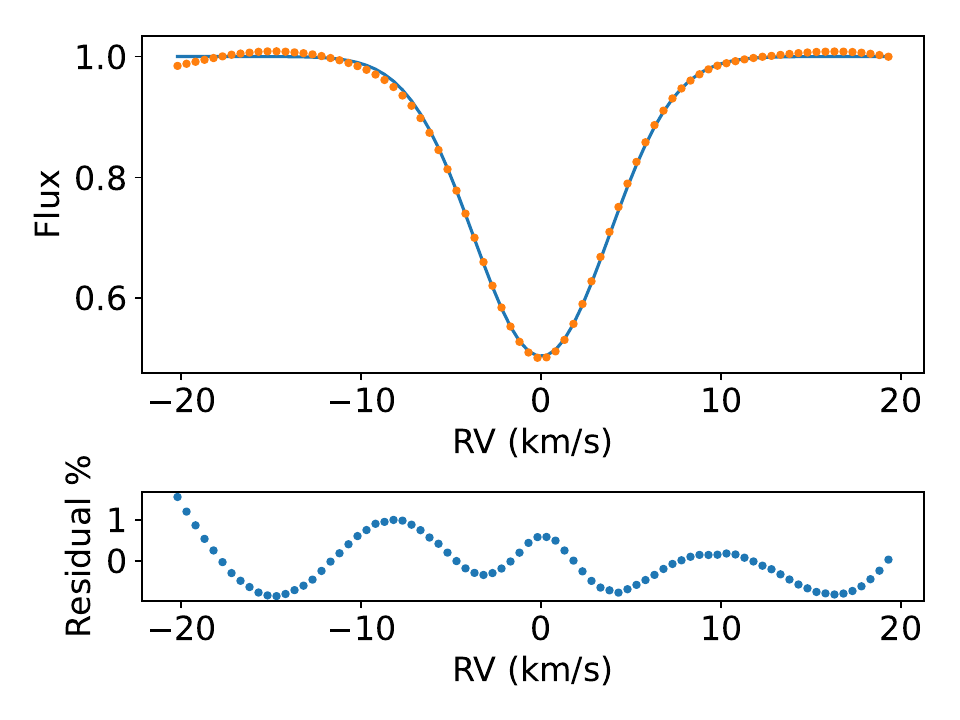}
    \caption{Corner plot (top) and master-out (bottom) master-out obtained with fitted values for the first night of observations of HD~209458\,b in bin [80,87] using Gaussian normalisation (left) and polynomial normalisation with different error treatment (right). In the bottom panel, the dotted orange line shows the observations, and the solid blue line shows the master-out values.}
    \label{GAUSS+PA TE}
\end{figure*}
\twocolumn

\begin{table}[!htbp]
\centering
\caption{Wavelength range and planet-star radius ratio ($R_p/R_{\star}$) values for HD~189733\,b.}
\small
\begin{tabular}{ccc}
\hline
\hline
Bin slices & $\lambda$ range (nm) & $R_p/R_{\star}$  \\
\hline
$ [0,19]    $ & 378.05–404.65   & 0.1565 $\pm$ 1.17e-3  \\
$ [20,35]   $ & 402.13–428.28   & 0.1595 $\pm$ 7.32e-4  \\
$ [36,47]   $ & 424.64–446.89   & 0.1568 $\pm$ 6.86e-4  \\
$ [48,59]   $ & 433.29–457.22   & 0.1603 $\pm$ 5.67e-4  \\
$ [60,63]   $ & 463.57–474.38   & 0.1607 $\pm$ 1.05e-3  \\
$ [64,67]   $ & 470.77–481.78   & 0.1607 $\pm$ 9.31e-4  \\
$ [68,71]   $ & 478.14–489.47   & 0.1583 $\pm$ 1.12e-3  \\
$ [72,75]   $ & 485.85–497.31   & 0.1598 $\pm$ 1.00e-3  \\
$ [76,79]   $ & 493.76–505.45   & 0.1604 $\pm$ 8.95e-4  \\
$ [80,83]   $ & 501.94–513.87   & 0.1578 $\pm$ 1.52e-3  \\
$ [84,87]   $ & 510.39–522.57   & 0.1586 $\pm$ 9.06e-4  \\
$ [88,91]   $ & 519.09–527.12   & 0.1604 $\pm$ 1.32e-3  \\
$ [92,95]   $ & 523.70–536.33   & 0.1567 $\pm$ 1.13e-3  \\
$ [96,99]   $ & 532.89–545.82   & 0.1578 $\pm$ 1.47e-3  \\
$ [100,103] $ & 542.41–555.65   & 0.1578 $\pm$ 1.06e-3  \\
$ [104,107] $ & 552.27–565.85   & 0.1607 $\pm$ 9.75e-4  \\
$ [108,111] $ & 562.50–576.42   & 0.1584 $\pm$ 1.65e-3  \\
$ [112,117] $ & 573.09–593.05   & 0.1607 $\pm$ 1.46e-3  \\
$ [120,123] $ & 595.60–610.66   & 0.1591 $\pm$ 9.07e-4  \\
$ [124,127] $ & 607.52–622.99   & 0.1550 $\pm$ 2.19e-3  \\
$ [128,135] $ & 619.92–649.22   & 0.1607 $\pm$ 1.37e-3  \\
$ [138,141] $ & 653.26–670.38   & 0.1613 $\pm$ 1.64e-3  \\
$ [142,147] $ & 667.62–692.97   & 0.1531 $\pm$ 3.21e-3  \\
$ [158,163] $ & 732.01–761.38   & 0.1558 $\pm$ 2.77e-3  \\
$ [166,169] $ & 769.11–790.64   & 0.1596 $\pm$ 1.12e-3  \\
\hline
\end{tabular}
\tablefoot{Bins were merged where excessive noise was present compared to \citet{Cristo2024}. A slight wavelength overlap exists between adjacent bins due to échelle spectrograph dispersion characteristics.}
\label{tab:HD1 Bins}
\end{table}

\begin{table}[h!]
\centering
\small
\setlength{\tabcolsep}{4pt}
\caption{Linear fit results for the transmission spectra of HD~189733\,b.}
\label{TS Rayleigh Fit}
\begin{tabular}{lccc}
\hline\hline
 & $\alpha$ & Intercept & $\langle R_p/R_{\star} \rangle$ \\
\hline
\multicolumn{4}{c}{Nominal} \\
\hline
First night  & $1.35 \pm 5.15$ & $0.1579 \pm 0.0113$ & $0.1602 \pm 0.0017$ \\
Second night & $5.40 \pm 6.36$ & $0.1446 \pm 0.0142$ & $0.1562 \pm 0.0021$ \\
Both nights  & $3.00 \pm 3.96$ & $0.1528 \pm 0.0089$ & $0.1587 \pm 0.0013$ \\
\hline
\multicolumn{4}{c}{No telluric correction (DRS 2.3.1)} \\
\hline
First night  & $-11.43 \pm 4.61$ & $0.1864 \pm 0.0103$ & $0.1606 \pm 0.0015$ \\
Second night & $-11.55 \pm 6.16$ & $0.1830 \pm 0.0135$ & $0.1570 \pm 0.0019$ \\
Both nights  & $-11.03 \pm 3.69$ & $0.1840 \pm 0.0082$ & $0.1593 \pm 0.0012$ \\
\hline
\end{tabular}
\tablefoot{The slope $\alpha$ is expressed in units of scale height $H = 190$~km \citep{Kasper2018MNRAS}. The intercept gives $R_p/R_{\star}$ at $\lambda = 0$, and the final column shows the wavelength-averaged $R_p/R_{\star}$.}
\end{table}

\begin{table}[!htbp]
\centering
\caption{Wavelength range and planet-star radius ratio ($R_p/R_{\star}$) values for HD~209458\,b.}
\small
\begin{tabular}{ccc}
\hline
\hline
Bin slices & $\lambda$ range (nm) & $R_p/R_{\star}$  \\
\hline
     $[0,7]$       & 377.15–390.34   & 0.1232 $\pm$ 1.24e-3  \\
     $[8,15]$      & 386.76–400.48   & 0.1251 $\pm$ 8.92e-4  \\
     $[16,23]$     & 396.87–411.15   & 0.1258 $\pm$ 6.21e-4  \\
     $[24,31]   $  & 407.53–422.42   & 0.1255 $\pm$ 4.96e-4  \\
     $[32,39]   $  & 418.78–434.31   & 0.1241 $\pm$ 4.80e-4  \\
     $[40,47]   $  & 430.67–446.89   & 0.1262 $\pm$ 4.17e-4  \\
     $[48,55]   $  & 443.26–460.22   & 0.1253 $\pm$ 5.13e-4  \\
     $[56,63]   $  & 456.60–474.38   & 0.1263 $\pm$ 4.78e-4  \\
     $[64,71]   $  & 470.77–489.42   & 0.1260 $\pm$ 5.01e-4  \\
     $[72,79]   $  & 485.85–505.45   & 0.1245 $\pm$ 4.96e-4  \\
     $[80,87]   $  & 501.94–522.57   & 0.1242 $\pm$ 4.28e-4  \\
     $[88,95]   $  & 519.13–536.33   & 0.1252 $\pm$ 5.27e-4  \\
     $[96,103]  $  & 532.89–555.65   & 0.1264 $\pm$ 4.76e-4  \\
     $[104,111] $  & 552.89–576.42   & 0.1264 $\pm$ 5.57e-4  \\
     $[112,117] $  & 573.12–598.80   & 0.1263 $\pm$ 1.04e-3  \\
     $[120,127] $  & 595.60–622.99   & 0.1283 $\pm$ 6.45e-4  \\
     $[128,135] $  & 619.92–649.22   & 0.1274 $\pm$ 7.21e-4  \\
     $[138,141] $  & 653.26–670.38   & 0.1290 $\pm$ 1.66e-3  \\
     $[142,147] $  & 667.62–692.97   & 0.1264 $\pm$ 1.31e-3  \\
     $[158,163] $  & 732.01–761.38   & 0.1260 $\pm$ 1.12e-3  \\
     $[166,169] $  & 769.11–790.64   & 0.1250 $\pm$ 2.04e-3  \\
\hline
\end{tabular}
\tablefoot{A 0.0005 offset was applied to align with the values from \citet{Santos2020}, following \citet{EsparzaBorges2022}. Bins were merged where excessive noise was present. A slight wavelength overlap exists between adjacent bins due to échelle spectrograph dispersion characteristics.}
\label{tab:HD2 Bins}
\end{table}

\begin{table}
\centering
\caption{Model comparison for the atmospheric retrieval of HD~209458\,b.}
\label{tab:model_comparison}
\begin{tabular}{lcc}
\hline\hline
Model & $\ln \mathcal{L}_{\mathrm{max}}$ & BIC \\
\hline
Na+TiO                 & 65.87 & $-105.38$ \\
TiO only               & 65.28 & $-104.57$ \\
Na+TiO+VO              & 65.24 & $-104.49$ \\
Na only                & 64.97 & $-103.94$ \\
Na+VO                  & 64.33 & $-102.66$ \\
NH$_3$                 & 63.69 & $-101.38$ \\
H$_2$O                 & 63.59 & $-101.18$ \\
NH$_3$+H$_2$O+Na       & 63.40 & $-100.80$ \\
VO only                & 62.16 & $-98.33$  \\
NH$_3$+H$_2$O+Na+TiO   & 60.70 & $-95.40$  \\
\hline
\end{tabular}
\tablefoot{Models are sorted by BIC (lower values indicate better fit). Interpretation following \citet{KassRaftery1995}: BIC difference $<$2 weak evidence; 2--6 positive evidence; 6--10 strong evidence; $>$10 very strong evidence against the model relative to the best-fitting model.}
\end{table}

\clearpage

\onecolumn
\section{Residual CCF matrices and atmospheric retrievals}

\begin{figure}[h!]
    \centering
    \includegraphics[width=\textwidth]{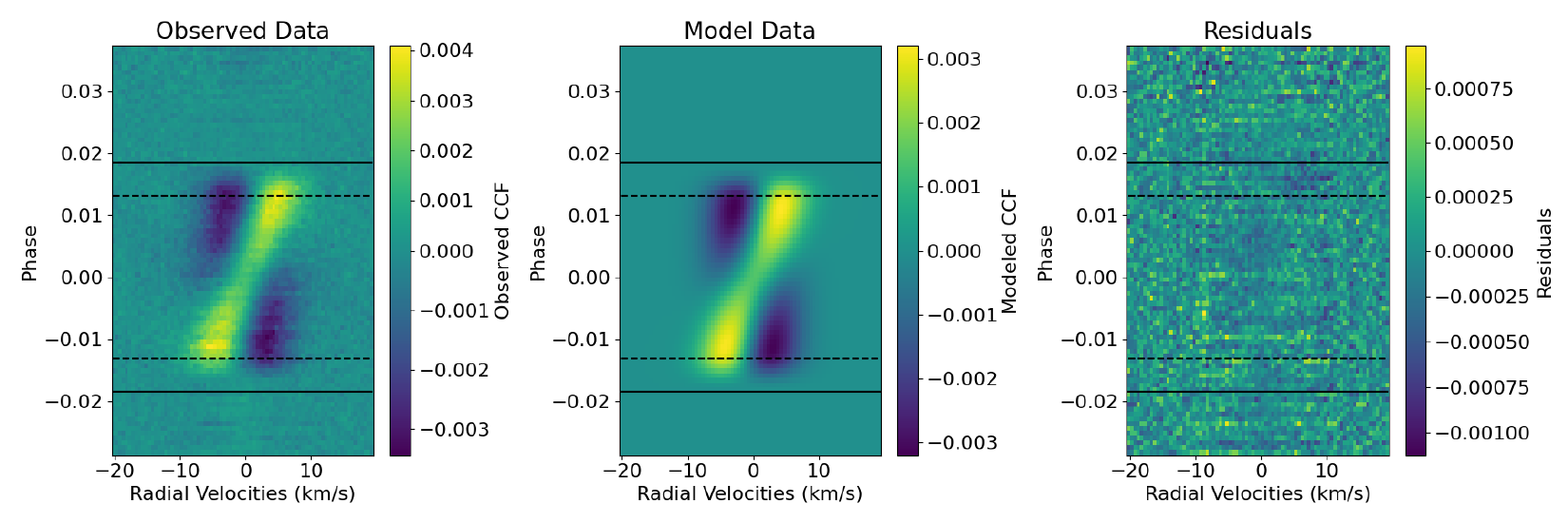}
    \includegraphics[width=\textwidth]{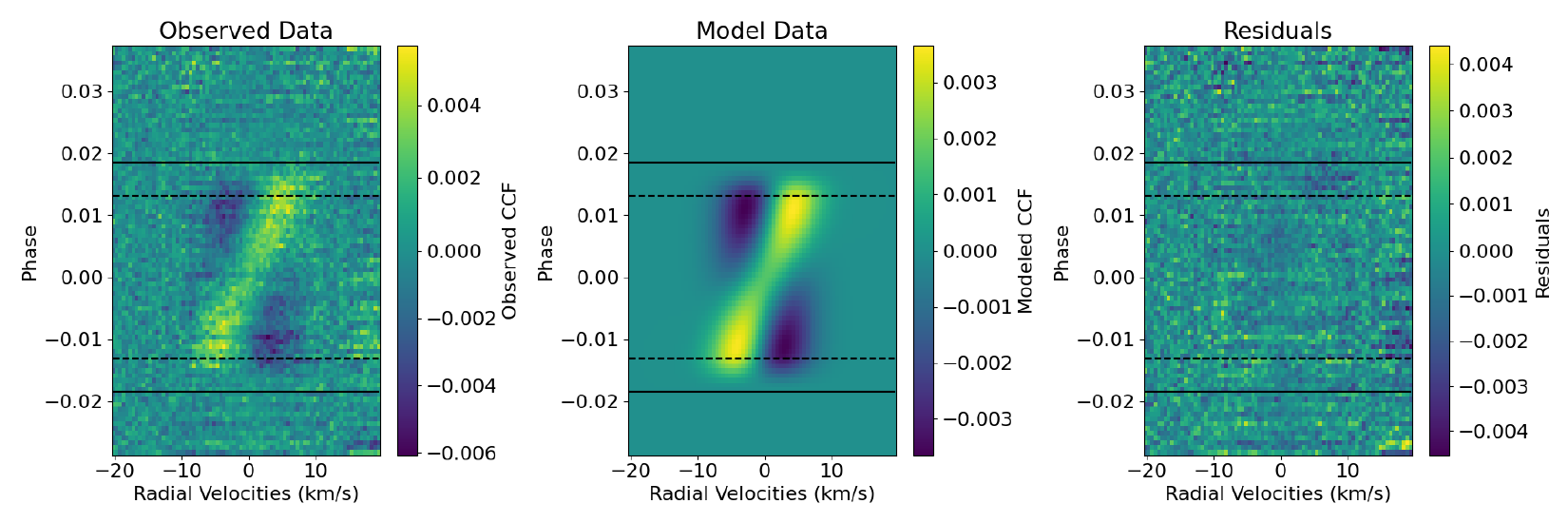}
    \includegraphics[width=\textwidth]{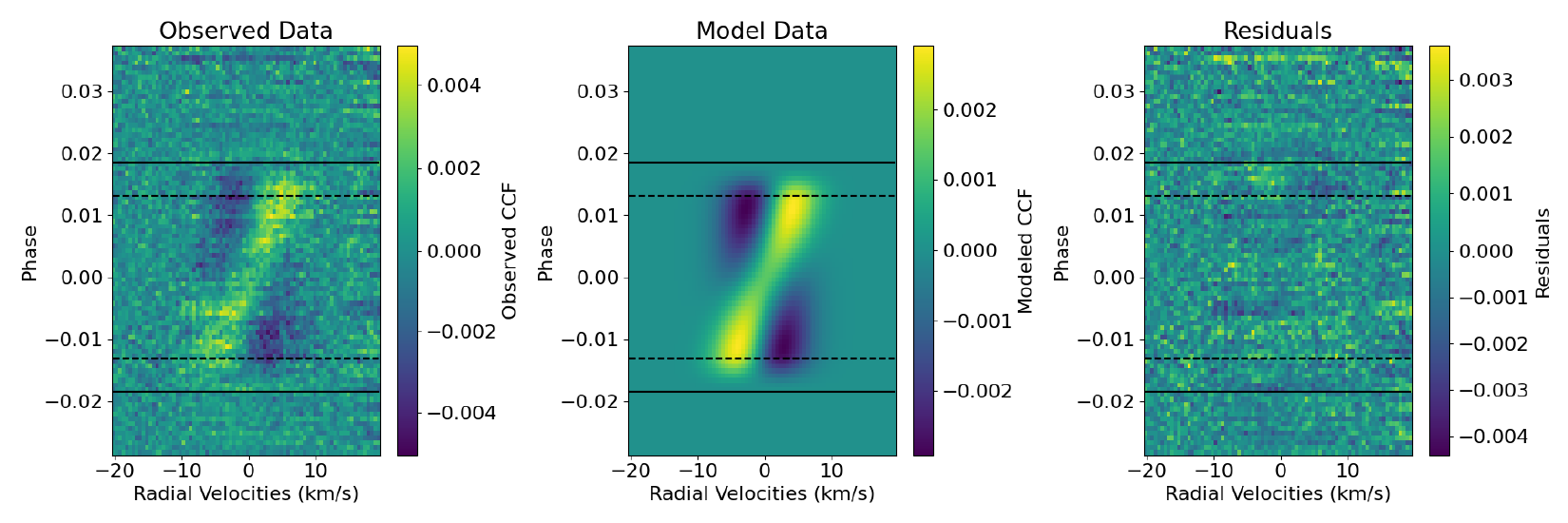}
    \caption{Residual CCF matrix (left), best-fit model (middle), and residuals (model $-$ observed). White light (top), blue bin [16,23] (middle), and red bin [128,135] (bottom) for HD~209458\,b, second night. The solid black lines correspond to the beginning and end of transit, and the dashed lines correspond to the end of ingress and beginning of egress.}
    \label{HD2A}
\end{figure}

\begin{figure}[h!]
    \centering
    \includegraphics[width=\textwidth]{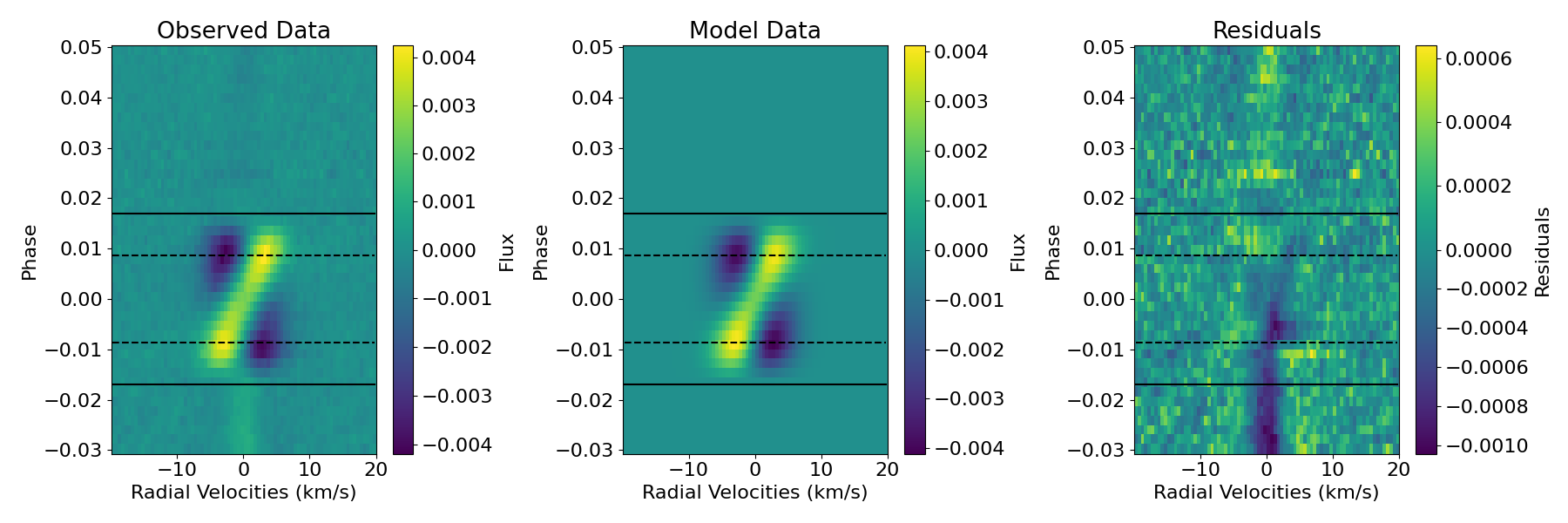}
    \includegraphics[width=\textwidth]{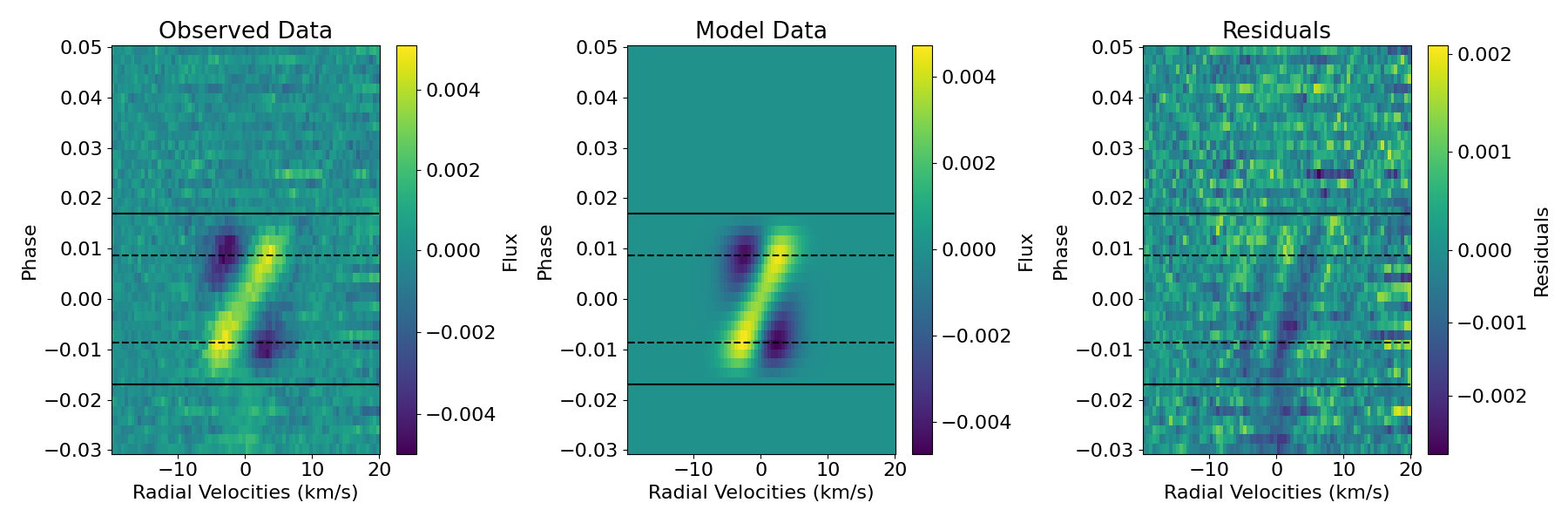}
    \includegraphics[width=\textwidth]{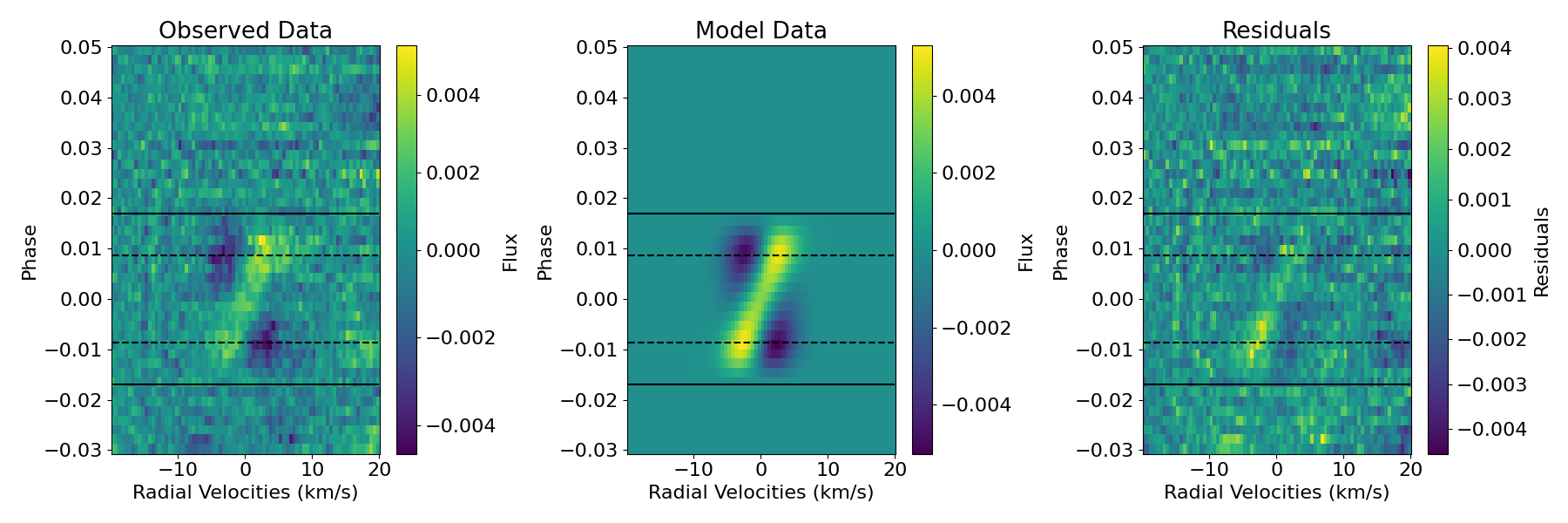}
    \caption{Residual CCF matrix (left), best-fit model (middle), and residuals (model $-$ observed, right). White light (top), blue bin [36,47] (middle), and red bin [158,163] (bottom) for HD~189733\,b, second night. The solid black lines correspond to the beginning and end of transit, and the dashed lines correspond to the end of ingress and beginning of egress.}
    \label{HD1A}
\end{figure}

\begin{figure}[h!]
    \centering
    \includegraphics[width=0.9\textwidth]{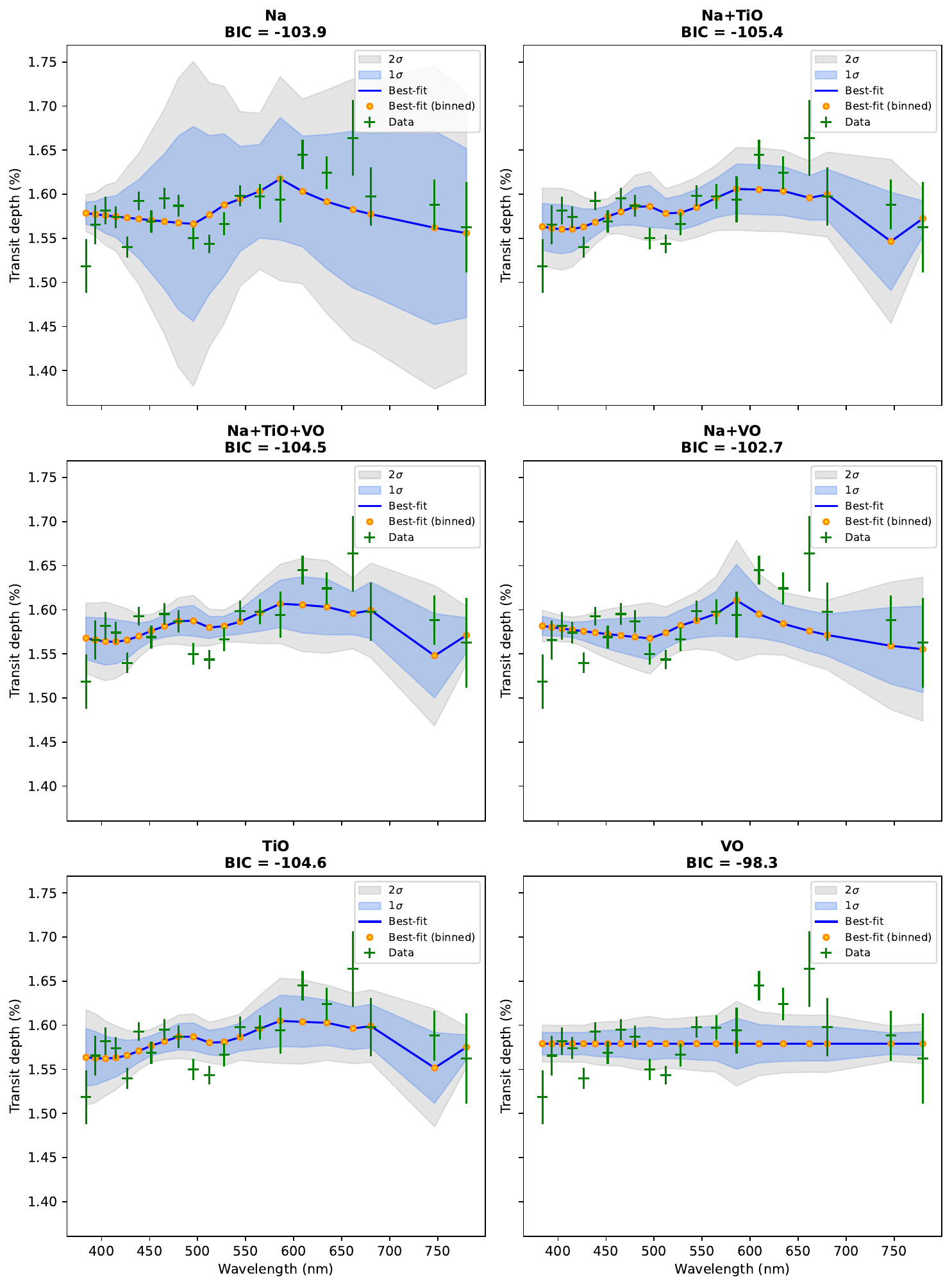}
    \caption{Atmospheric retrieval results for HD~209458\,b showing MCMC posterior distributions for six atmospheric models. Each panel displays the observed transmission spectrum (green crosses with error bars), binned best-fit model (orange circles), MCMC mean spectrum (blue circles), 1$\sigma$ credible interval (blue-shaded), and 2$\sigma$ credible interval (grey-shaded). The models are sorted by BIC, with the corresponding values shown in the panel titles.}
    \label{fig:platon_fits_vis}
\end{figure}
\begin{figure}[h!]
    \centering
    \includegraphics[width=0.9\textwidth]{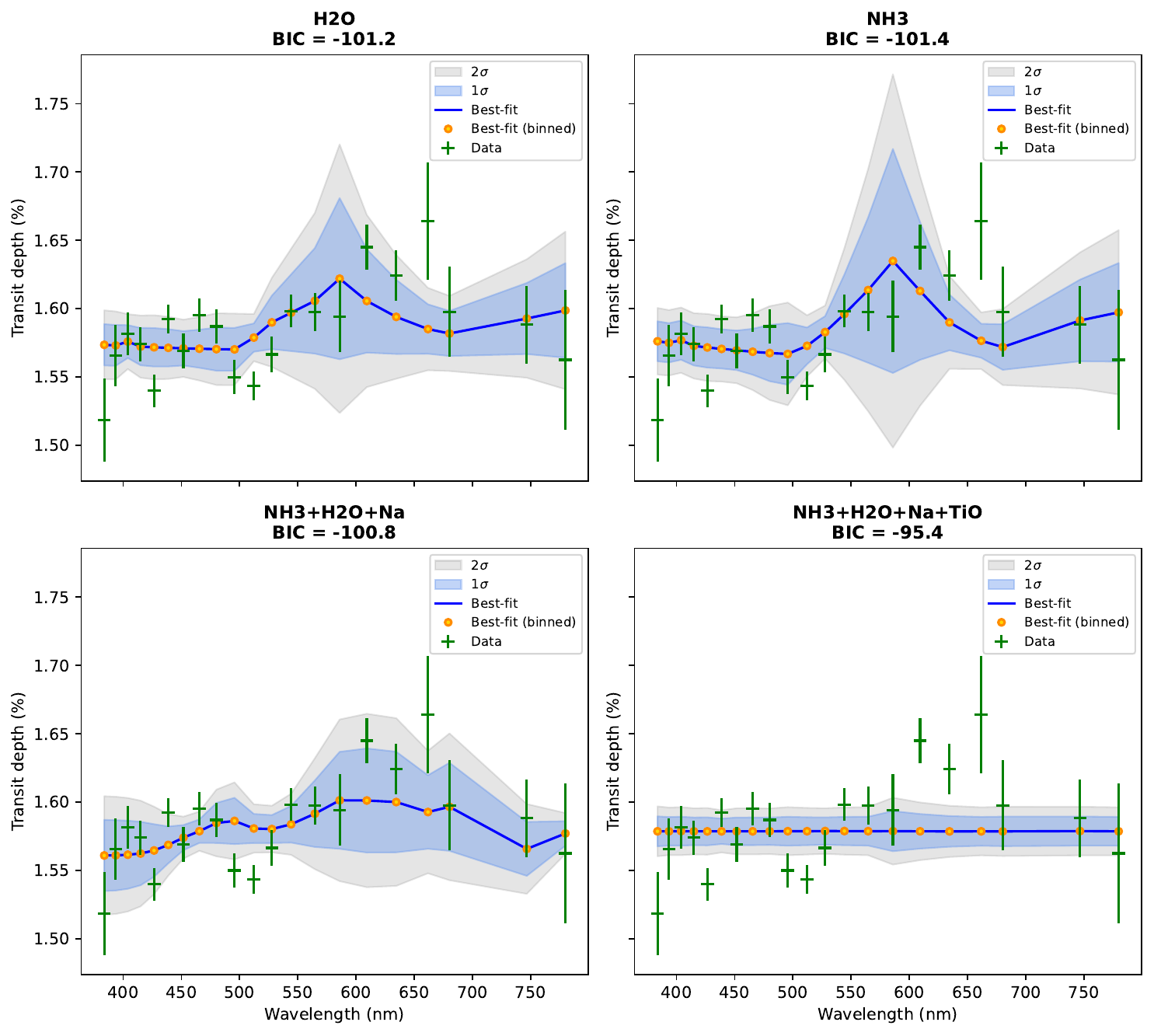}
    \caption{Atmospheric retrieval results for HD~209458\,b showing MCMC posterior distributions for six atmospheric models. Each panel displays the observed transmission spectrum (green crosses with error bars), binned best-fit model (orange circles), MCMC mean spectrum (blue circles), 1$\sigma$ credible interval (blue-shaded), and 2$\sigma$ credible interval (grey-shaded). The models are sorted by BIC, with the corresponding values shown in the panel titles.}
    \label{fig:platon_fits_nir}
\end{figure}
\end{appendix}
\end{document}